\pdfoutput=1
\documentclass[a4paper,11pt]{article}
\usepackage{jcappub}
\usepackage{aas_macros}
\usepackage{bm}
\usepackage{subfigure}
\usepackage[usenames,svgnames,dvipsnames]{xcolor}
\usepackage{array}
\usepackage{bbm}
\usepackage{float}

\usepackage{graphicx}
\graphicspath{{figures/}}

\usepackage[T1]{fontenc}
\usepackage[utf8]{inputenc}
\usepackage{lmodern}

\hypersetup{
    colorlinks=true,
    urlcolor=SteelBlue,
    linkcolor=red,
    citecolor=blue,
}
\usepackage[all]{hypcap}
\usepackage{orcidlink}

\usepackage{microtype}

\newcommand{\tour}{%
\begin{figure*}[t!]
\centering
\includegraphics{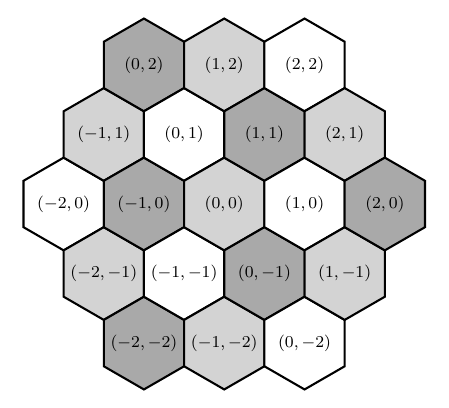}
\includegraphics{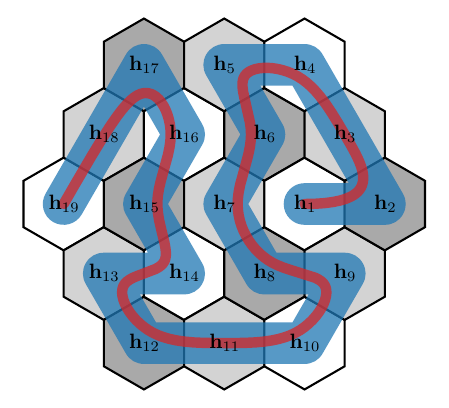}
\caption{\label{fig:tour} Construction of the curve used to place the constraints. \emph{Left:} axial coordinates of the $19$ cells on the hexagonal board of radius $R=2$. \emph{Right:} a Hamiltonian path connecting every cell center once (blue), with labels $\mathbf{h}_{i}$ indicating the visiting order, and the cubic B-spline defined by the ordered centers as control points (red). The spline rounds the polygonal corners to provide a smooth local frame for the derivative constraints; it need not pass through the interior control points.}
\end{figure*}
}

\newcommand{\grf}{%
\begin{figure*}[t!]
\centering
\includegraphics{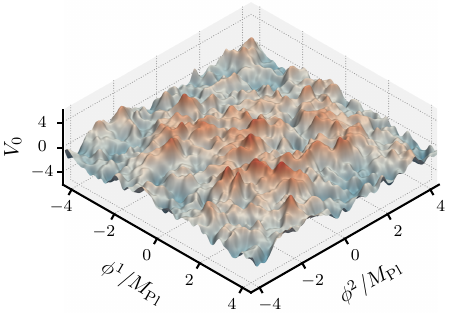}
\includegraphics{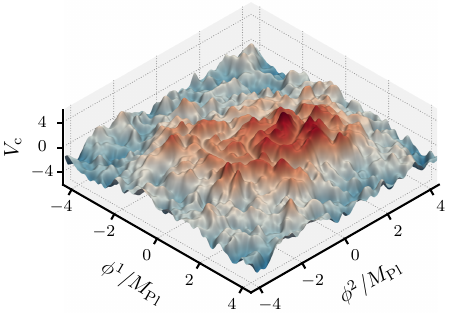}
\includegraphics{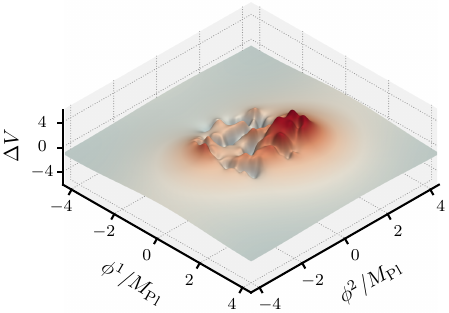}
\includegraphics{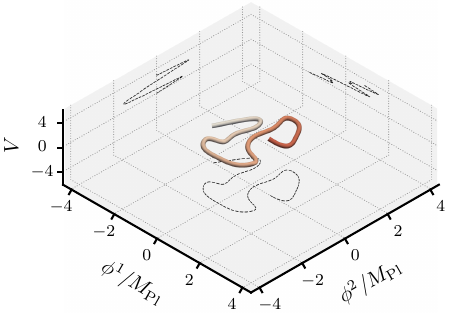}
\caption{\label{fig:rnd-potentials} Effect of Gaussian conditioning on a single potential realization. Potential values are shown in the dimensionless normalization of section \ref{subsec:uncnst-grf}, and field coordinates are shown in units of $M_{\rm Pl}$. \emph{Upper left:} unconstrained potential $V_0$. \emph{Upper right:} corresponding constrained potential $V_{\rm c}$. \emph{Lower left:} the correction $\Delta V=V_{\rm c}-V_{0}$. \emph{Lower right:} the constraint curve, with its projection onto the field-space plane shown as a dashed line. Comparing the surfaces shows how the correction reshapes the original landscape around the prescribed curve.}
\end{figure*}
}

\newcommand{\cnstloc}{%
\begin{figure*}[t!]
\centering
\includegraphics{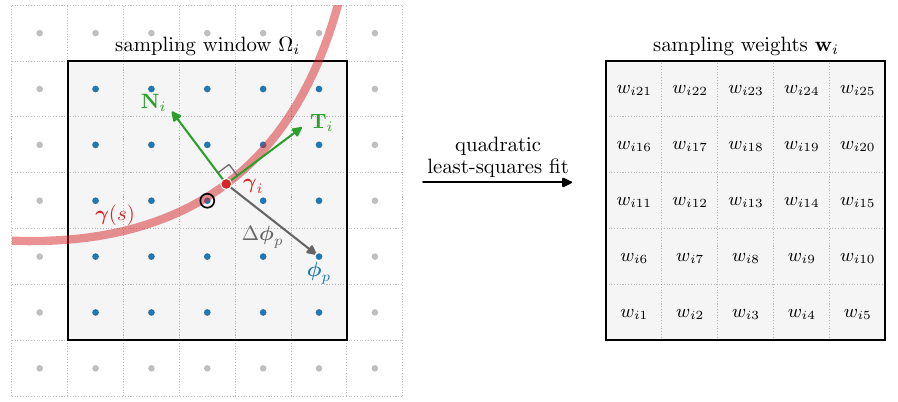}
\caption{\label{fig:cnst-loc} Construction of the local sampling weights. \emph{Left:} the constraint point $\boldsymbol{\gamma}_{i}$ lies off the Cartesian grid on the prescribed curve $\boldsymbol{\gamma}(s)$. The shaded window $\Omega_i$ contains the 25 sampled nodes and is centered on the nearest grid node (black circle). The arrows identify the local tangent–normal frame and an illustrative displacement $\Delta\boldsymbol{\phi}_{p}$. \emph{Right:} the weights $w_{ip}$ for evaluating the locally fitted quadratic polynomial at $\boldsymbol{\gamma}_{i}$ are displayed at the positions of their corresponding nodes, with indices increasing from left to right and then from bottom to top. This construction connects the curve-based constraints to a linear sampling operator whose weights depend on the sampling geometry rather than the random field realization.}
\end{figure*}
}

\newcommand{\efolds}{%
\begin{figure*}[t!]
\centering
\includegraphics{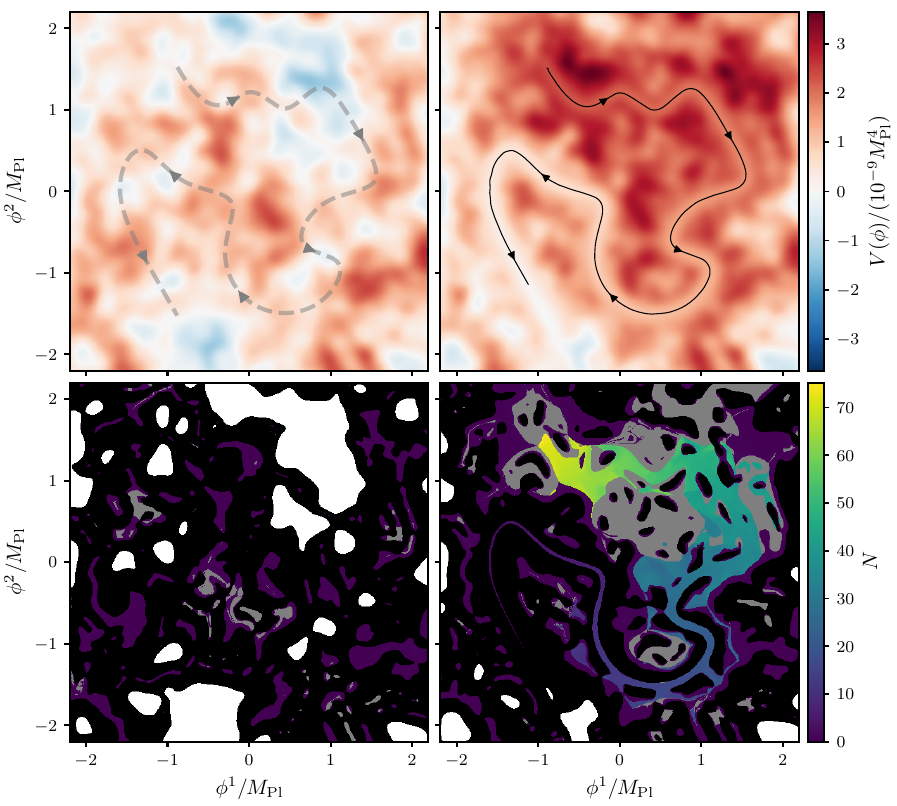}
\caption{\label{fig:efolds} Potential structure and background evolution before and after conditioning. \emph{Upper left:} unconstrained potential with the prescribed constraint curve (dashed gray). \emph{Upper right:} constrained potential with the dynamically evolved trajectory (black); arrows indicate the direction of motion. \emph{Lower panels:} accumulated e-folds from different initial field positions in the corresponding potentials, using the initial-velocity prescription of subsection \ref{subsec:inflation}. Black denotes zero recorded e-folds, while white marks trajectories for which the evolution encounters $V \leq 0$. Gray identifies trajectories satisfying the numerical trapping criterion or reaching the integration limit without an end to inflation. The comparison illustrates how conditioning changes the expansion history without requiring the fields to follow the prescribed curve.}
\end{figure*}
}

\newcommand{\constraints}{%
\begin{figure*}[t!]
\centering
\includegraphics{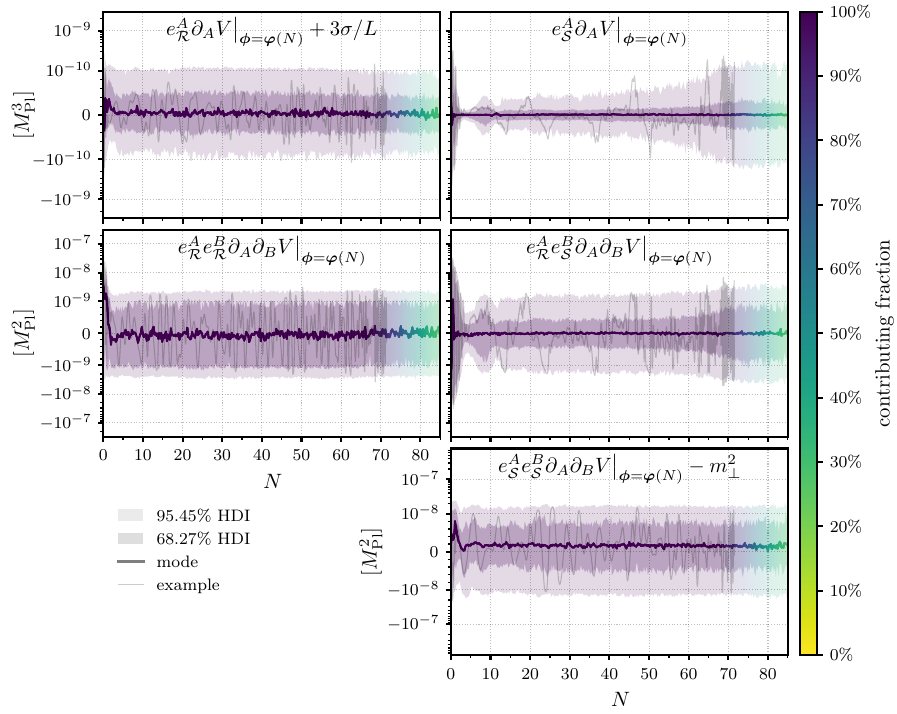}
\caption{\label{fig:constraints} Differences between the potential derivatives encountered along the dynamical trajectories and their construction targets. The upper row shows the differences between the longitudinal and transverse gradient components and their corresponding target values. The middle-left, middle-right, and lower-right panels show the corresponding differences for the longitudinal, mixed, and transverse Hessian projections, respectively. The solid curve denotes the mode, while the darker and lighter shaded regions represent the $68.27\%$ and $95.45\%$ highest-density regions, respectively, across the ensemble of 1024 constrained realizations. Color indicates the fraction contributing at each elapsed e-fold $N$; the thin black semitransparent curve shows the realization in figure \ref{fig:efolds}. These differences include changes in evaluation position and frame relative to the constraint curve, so they do not measure constraint-enforcement errors alone.}
\end{figure*}
}

\newcommand{\srstparams}{%
\begin{figure*}[t!]
\centering
\includegraphics{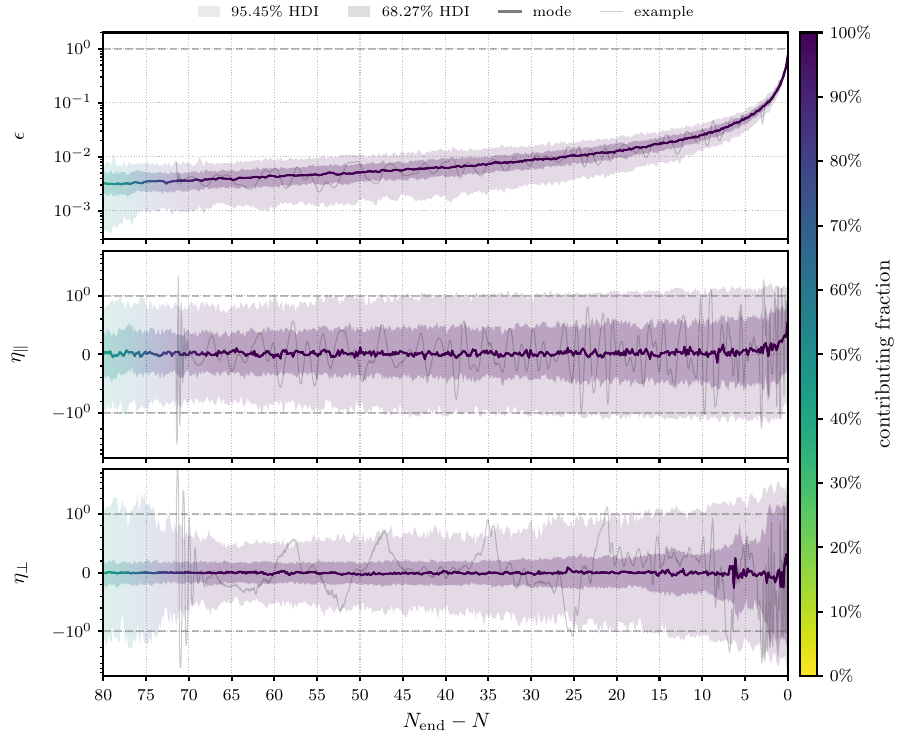}
\caption{\label{fig:srst-params} Background evolution aligned at the end of inflation. From top to bottom, the panels show the Hubble slow-roll parameter $\epsilon$, the longitudinal acceleration parameter $\eta_{\parallel}$, and the signed turn parameter $\eta_{\perp}$, as functions of the remaining e-folds $N_{\rm end}-N$. Evolution proceeds from left to right, with the end of inflation at the right boundary. Dashed horizontal lines mark unit magnitude. Highest-density regions, contributing fractions, and the example realization follow the conventions of figure \ref{fig:constraints}. The separate acceleration and turn diagnostics distinguish changes in the fields’ speed from changes in their direction.}
\end{figure*}
}

\newcommand{\spectramode}{%
\begin{figure*}[t!]
\centering
\includegraphics{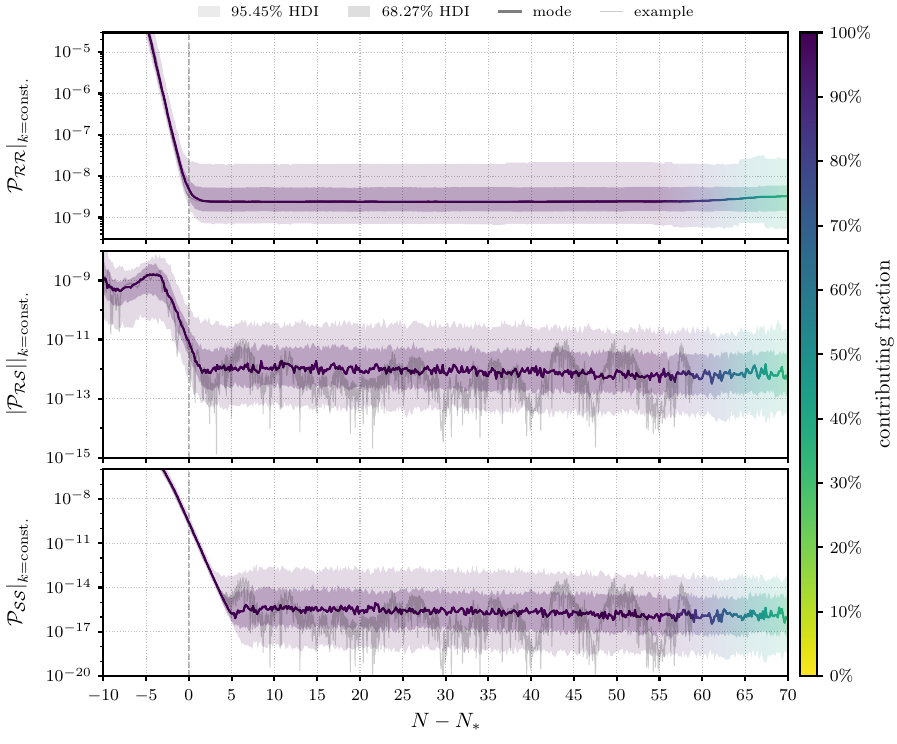}
\caption{\label{fig:ps-mode} Evolution of the curvature power spectrum (top), the magnitude of the curvature–isocurvature cross-spectrum (middle), and the isocurvature power spectrum (bottom) for modes initialized at $N_{\rm in}=2.5$. Each mode retains a fixed comoving wavenumber within its realization, and time is measured relative to its own horizon crossing, $k=a(N_{*})H(N_{*})$, marked by the vertical dashed line. The modal curves and $68.27\%$ and $95.45\%$ highest-density regions follow the conventions of figure \ref{fig:constraints}, and the thin gray curve corresponds to the realization shown in figure \ref{fig:efolds}. This alignment compares the transition through horizon crossing and the subsequent evolution of the spectra; it does not select a common comoving wavenumber across the ensemble.}
\end{figure*}
}

\newcommand{\spectrafull}{%
\begin{figure*}[t!]
\centering
\includegraphics{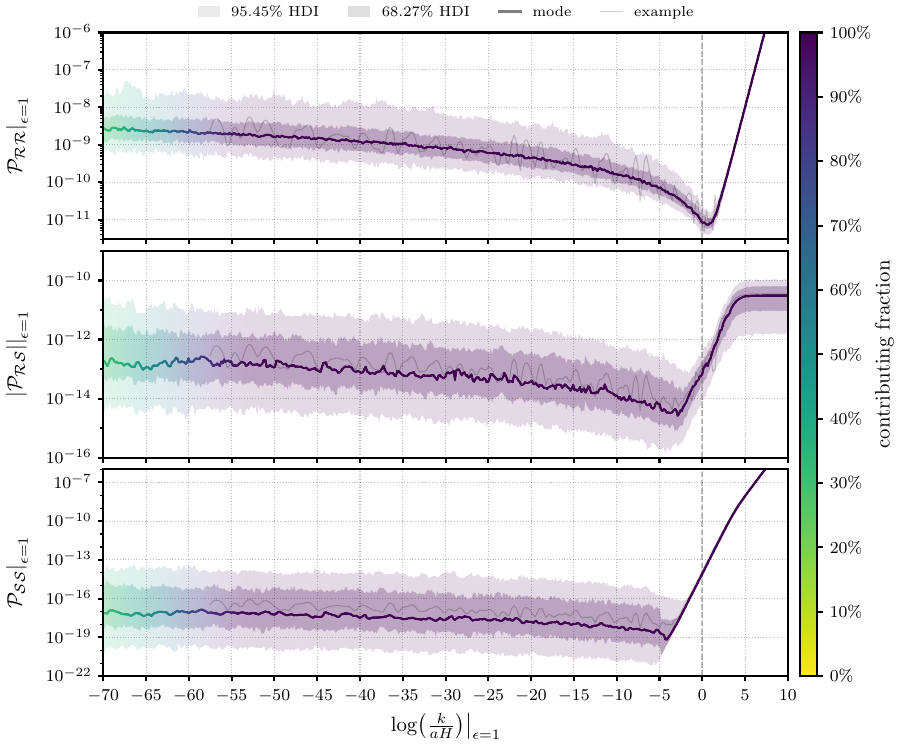}
\caption{\label{fig:ps-full} Curvature power spectrum, magnitude of the curvature–isocurvature cross-spectrum, and isocurvature power spectrum, from top to bottom, evaluated at the end of inflation for modes initialized at successive times. The horizontal coordinate expresses each comoving wavenumber relative to the comoving Hubble scale at the end of inflation of the corresponding realization, $\log[k / (a_{\rm end} H_{\mathrm{end}})]$. The vertical dashed line separates modes outside the Hubble radius at that time (left) from modes still inside it (right). The modal curves and highest-density regions follow the conventions of figure \ref{fig:constraints}, with the figure \ref{fig:efolds} realization shown in gray. The subhorizon portion describes fluctuations that should not be interpreted as frozen primordial perturbations.}
\end{figure*}
}

\newcommand{\pivotpanels}{%
\begin{figure*}[t!]
\centering
\includegraphics{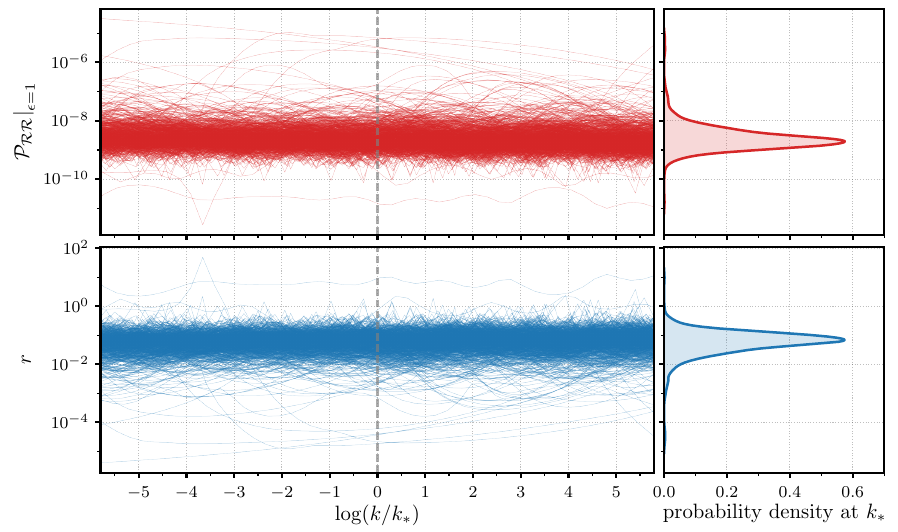}
\caption{\label{fig:pivot-panels} Curvature power spectra (top) and tensor-to-scalar ratios (bottom) at the end of inflation. The thin curves in the left panels represent individual constrained potential realizations, with wavenumbers expressed relative to their respective pivot scales. The vertical dashed line marks $k=k_{*}$. The right panels show Gaussian kernel density estimates of the corresponding distributions per unit logarithmic interval at the pivot. While individual spectra exhibit nontrivial scale dependence, the pivot distributions reveal the characteristic amplitudes and their statistical dispersion across the ensemble.}
\end{figure*}
}

\newcommand{\ellipsoid}{%
\begin{figure*}[t!]
\centering
\includegraphics{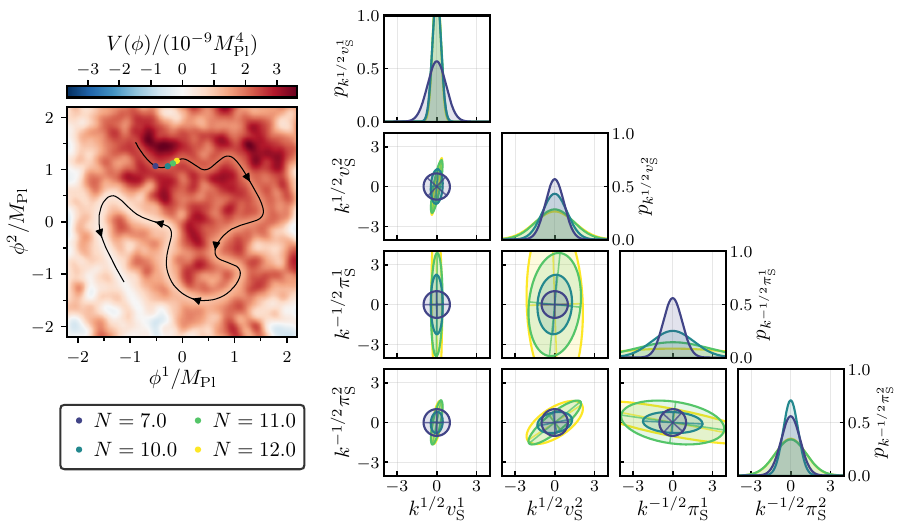}
\caption{\label{fig:ellipsoid} Evolution of the Gaussian phase-space distribution of a single mode initialized at $N_{\rm in}=0.5$. Colored markers on the potential map identify the trajectory positions at the four times shown in the legend. Matching colors in the diagonal panels show the one-dimensional marginal distributions of the rescaled field and momentum variables, $k^{1/2} v_{\rm S}^{A}$ and $k^{-1/2} \pi_{\rm S}^{A}$; the off-diagonal panels show projections of the Wigner ellipsoid onto their coordinate planes. The variables are expressed in a fixed Cartesian field-space basis, and either quadrature sector gives the same distributions. Changes in widths and ellipse orientations display the development of squeezing and correlations, while the four-dimensional volume enclosed by the Wigner ellipsoid remains conserved.}
\end{figure*}
}

\newcommand{\lindeprofile}{%
\begin{figure*}[t!]
\centering
\includegraphics{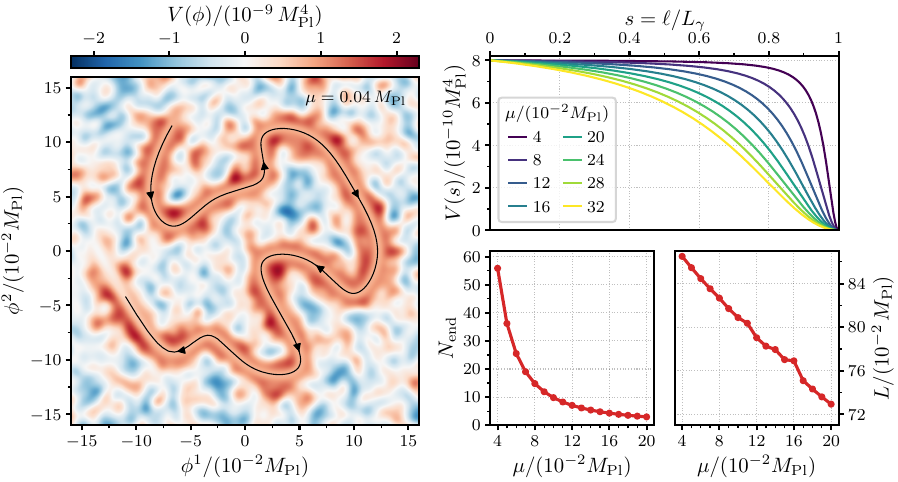}
\caption{\label{fig:potential-linde} Polynomial plateau profiles and the resulting inflationary evolution. \emph{Left:} a constrained Gaussian random potential with $\mu = 0.04 \, M_{\rm Pl}$, together with its background trajectory; arrows indicate the direction of motion. \emph{Upper right:} target profiles for different values of $\mu$, at fixed initial potential height and prescribed curve geometry, with $s$ denoting normalized arc length along the prescribed curve. \emph{Lower panels:} the final number of e-folds $N_{\rm end}$ and the dynamical trajectory length $L$ as functions of $\mu$.}
\end{figure*}
}

\begin{document}

\title{Inflationary dynamics in constrained Gaussian random potentials}
\author[a]{Andrei V.\ Frolov\orcidlink{0000-0002-1984-8234}\,,}
\emailAdd{frolov@sfu.ca}
\author[a]{Guillermo F.\ Quispe Pe\~na\orcidlink{0009-0000-3775-6520}\,}
\emailAdd{gfq@sfu.ca}
\affiliation[a]{Department of Physics, Simon Fraser University,\\
8888 University Drive, Burnaby, V5A 1S6, BC, Canada}
\author[b]{and Jos\'{e} T. G\'{a}lvez Ghersi\orcidlink{0000-0001-7289-3846}}
\emailAdd{jgalvezg@utec.edu.pe}
\affiliation[b]{Department of Sciences, University of Engineering and Technology,\\
Jr.\ Medrano Silva 165, Barranco 15063, Lima, Peru}

\abstract{While the inflationary paradigm is well supported by observations, little is known about the nature of the inflaton fields and their potential. Random potentials are often explored in the context of the string theory landscape, although sufficiently long inflationary stages are uncommon in unconstrained realizations. Motivated by the observational evidence for inflation, we construct constrained Gaussian random potentials containing long, winding valleys designed to support extended inflationary evolution. These valleys can accommodate long trajectories within bounded regions of field space without requiring comparably large net field displacements. We investigate the resulting inflationary dynamics and primordial perturbations across an ensemble of constrained random potentials, exploring how the underlying landscape influences the evolution of the fields and their fluctuations. A separate construction with a polynomial plateau illustrates how a shallow longitudinal profile can sustain prolonged inflation along a trajectory of sub-Planckian length. Our results provide a statistical framework for investigating the dynamics and primordial signatures of multifield inflation in constrained random landscapes.}

\date{\today}

\maketitle

\section{Introduction}

Inflation provides a compelling mechanism for generating the primordial perturbations that seeded the large-scale structure of the Universe \cite{Guth:1980zm, Linde:1981mu}. However, the limited set of inflationary observables accessible to us is insufficient to reconstruct uniquely the underlying dynamics, particularly in multifield theories where the potential can be an arbitrary function of several fields. The effective field theory of inflation addresses part of this difficulty by organizing the dynamics of fluctuations around an inflationary background in terms of a restricted set of operators and coefficients without requiring a complete specification of the underlying microscopic theory \cite{Cheung:2007st, Senatore:2010wk}. This perspective makes it possible to identify common observational behavior across otherwise distinct models. It does not, however, determine how frequently such effective descriptions arise within a given statistical ensemble of potentials or how their predictions vary across realizations of the underlying landscape.

Random potentials provide a complementary approach in which the scalar potential is treated as a realization drawn from a statistical ensemble. The statistical framework for constructing constrained realizations of Gaussian random fields was developed in the context of cosmological initial conditions \cite{Bardeen:1985tr, Bond:1987ub}, where path-integral methods motivated iterative sampling algorithms \cite{Bertschinger_1987}. Subsequent work introduced an exact, noniterative algorithm for generating constrained realizations by applying covariance-weighted corrections to unconstrained fields, allowing constraints to be imposed on arbitrary linear functionals of the field \cite{1991ApJ...380L...5H}. Further developments addressed the imposition of numerous constraints on regular lattices and the construction of fields with prescribed local geometrical properties \cite{1993ApJ...415L...5G,1996MNRAS.281...84V}. Complementary advances established multiscale techniques for the numerical generation of Gaussian random fields in cosmological simulations \cite{Bertschinger:2001ng}. We apply the constrained-realization method to construct random potentials with prescribed values and derivatives at discrete points along a meandering curve in field space. Applied to inflation, such an ensemble-based description makes it possible to investigate which dynamical and observational properties persist across broader regions of theory space. Early studies used random-matrix arguments and explicit random landscapes to examine inflationary trajectories and their observables \cite{Aazami:2005jf,Frazer:2011br,Battefeld:2012qx}. Extensions to many fields motivated local constructions based on Dyson Brownian motion and related random-matrix techniques \cite{Marsh:2013qca,Bachlechner:2014rqa,Freivogel:2016kxc}, considerably reducing the computational cost of exploring high-dimensional landscapes.

Most approaches to random inflationary landscapes share a common construction procedure: a potential is generated from a statistical ensemble and its dynamics are subsequently explored to determine whether a sufficiently long and phenomenologically viable inflationary trajectory exists. This procedure naturally addresses the probability of inflation within a given ensemble, but also motivates a complementary question: once local potential structures favorable to prolonged inflation are prescribed, how much of the stochastic structure of the surrounding landscape remains relevant to its cosmological predictions?

In this work, we address the latter question by reversing the usual construction. Rather than generating an unconstrained random potential and subsequently searching for inflation, we first construct a prospective inflationary valley. To accommodate extended valleys within bounded regions of field space, we tessellate the relevant domain using hexagonal tiles and construct a Hamiltonian path in the graph-theoretical sense, namely, an ordered sequence of adjacent vertices that visits every vertex exactly once. A smooth representation of this path defines the intended valley geometry rather than a dynamical trajectory of the inflationary fields. We prescribe the potential and its derivatives at discrete locations along this curve and embed the resulting structure within a constrained realization of a Gaussian random field. Our construction thus occupies an intermediate position between conventional model building, in which the potential is fully prescribed, and unconstrained random landscapes, in which the occurrence of inflation itself is a statistical outcome. By exploring different valley geometries and realizations of the surrounding landscape, we investigate which features of the resulting dynamics and observables persist across the ensemble.

Importantly, the stochastic environment does not necessarily disrupt the slow-roll evolution of the background. In a multifield system, the slow-roll and slow-turn conditions characterize different aspects of the dynamics: the former constrain acceleration along the direction of motion and the evolution of the kinetic energy, while the latter constrain changes in the direction of the field-space velocity. Our construction can therefore sustain slow-roll inflation while stochastic gradients orthogonal to the trajectory generate transverse accelerations and departures from slow turn. The slow-turn condition provides a natural diagnostic of these effects, allowing the ensemble to probe different degrees of trajectory bending and genuinely multifield evolution without requiring inflation itself to be interrupted.

These departures are particularly important for the perturbations. Bending of the background trajectory couples the adiabatic and isocurvature sectors, allowing power to be transferred between them as the fields evolve. Following this transfer for each realization provides a direct measure of how the stochastic structure transverse to the prescribed trajectory influences the primordial perturbations. At the ensemble level, the corresponding observables and measures of adiabatic--isocurvature transfer can be averaged over realizations, with their dispersion providing a measure of whether the resulting predictions are statistically robust or remain sensitive to the particular realization of the random landscape.

The numerical evolution of perturbations through a large ensemble of such trajectories is itself challenging. Inflationary trajectories evolving along the meandering valleys can undergo repeated episodes of adiabatic--isocurvature mixing. We therefore employ the symplectic evolution scheme for scalar-field perturbations developed in ref.\,\cite{Pena:2026xgn}. By separating the rapidly varying phases from the evolution of the mode amplitudes while preserving the underlying phase-space structure of the perturbation system, this formulation enables the efficient and accurate numerical evolution of the large set of trajectories considered here.

The resulting framework separates the occurrence of inflation from the statistical problem of its predictions. At the background level, the ensemble statistically favors slow-roll evolution, while the distributions of the longitudinal and transverse acceleration parameters peak near zero but exhibit broad highest-density intervals. The construction thus allows slow-roll evolution to coexist with departures from slow turn without precluding departures from slow roll itself. At the perturbative level, departures from slow turn generate realization-dependent patterns of adiabatic--isocurvature transfer that can be followed reliably and compared statistically across the ensemble. This provides a controlled setting for investigating which properties of primordial observables are governed primarily by the prescribed inflationary structure and which retain information about the stochastic landscape in which that structure is embedded.

The remainder of this paper is organized as follows. In section \ref{sec:GRF_method}, we introduce a method for generating constrained Gaussian potentials containing inflationary valleys constructed from Hamiltonian paths and designed to sustain a sufficient number of inflationary e-folds without requiring large net field displacements. In section \ref{sec:dyn_setup}, we study the evolution of the background fields and their perturbations along these meandering inflationary valleys. For each realization, we assess the slow-roll and slow-turn conditions and examine the coupled evolution of adiabatic and isocurvature perturbations. All $1024$ realizations in the linear-target ensemble sustain a sufficient number of inflationary e-folds, demonstrating the effectiveness of the constrained construction. For the geometric parameters controlling the constrained Gaussian potentials considered here, we find that the primordial perturbations exhibit broadly similar amplitudes across the ensemble, despite the presence of realization-dependent spectral features. By fitting the curvature and tensor spectra over finite ranges of wavenumbers around a pivot scale, we investigate the statistical properties of the scalar amplitude, the spectral index and its running, and the tensor-to-scalar ratio, as well as their sensitivity to the range of scales over which these quantities are inferred. In section \ref{sec:polynomial-potentials}, we examine a separate family of polynomial plateau potentials and show that extended inflation can occur along a trajectory of sub-Planckian length. We discuss our results in section \ref{sec:disc}. Appendix \ref{app:Fourier_imp} gives the exact Fourier point-evaluation method used in section \ref{sec:polynomial-potentials}.

\section{Gaussian random fields}
\label{sec:GRF_method}

We construct the scalar potential as a constrained realization of a Gaussian random field in two-dimensional field space. A Gaussian ensemble is specified by its mean and two-point covariance, which determine the joint distribution of any finite collection of field values and linear derivative functionals. This structure allows local information about the potential to be prescribed through Gaussian conditioning, while retaining stochastic freedom in the remaining degrees of freedom. Our aim is to use this freedom to generate random landscapes containing a sequence of descending, transversely confining regions arranged along a meandering curve.

The construction proceeds by first specifying the unconstrained ensemble through its field-space power spectrum. We then generate a Hamiltonian path on a finite hexagonal lattice and use a smooth spline representation to define the locations and orientations of the constraints. At discrete points along this curve, we prescribe target values for the potential, its gradient, and its Hessian. These quantities are represented by linear sampling functionals on the numerical grid, and their joint covariance determines the correction required to obtain a constrained realization. The resulting conditions specify the local structure of the potential at the sampling locations; the background motion in each realization is determined separately by the dynamical equations studied in section \ref{sec:dyn_setup}.

\subsection{Unconstrained Gaussian random field}
\label{subsec:uncnst-grf}

Before prescribing the potential along a trajectory, we must specify the ensemble from which the surrounding landscape is drawn. This ensemble determines how rapidly the potential varies across field space and how strongly its values, gradients, and Hessian components are correlated. These correlations will subsequently determine how imposing local constraints modifies the potential elsewhere.

We denote an unconstrained realization by $V_{0} (\boldsymbol{\phi})$. Gaussianity means that any finite collection of its values has a joint Gaussian distribution, so the ensemble is completely specified by its mean and covariance. We choose a vanishing ensemble mean and require statistical homogeneity: before imposing constraints, the statistics should not depend on the location in field space. The covariance therefore depends only on the separation between two points,
\begin{equation}
    \langle V_{0} (\boldsymbol{\phi}) \rangle = 0 \, , \quad \langle V_{0} (\boldsymbol{\phi}) , V_{0} (\boldsymbol{\phi}^{\prime}) \rangle = C(\boldsymbol{\phi}-\boldsymbol{\phi}^{\prime}) \, .
\end{equation}
Here and throughout this section, angle brackets denote an average over unconstrained realizations. The function $C$ measures how much knowing the potential at one point tells us about its value at another. Its form is part of our statistical model of the landscape.

For numerical generation, we represent the potential on the periodic field-space domain $[-l_{1},l_{1}] \times [-l_{2},l_{2}]$, with opposite boundaries identified. Periodicity allows a Fourier representation and makes correlations across the domain straightforward to implement. It is a property of the numerical ensemble, rather than a requirement on the underlying inflationary theory. Sampling each coordinate direction at $N_{A}$ equally spaced points gives
\begin{equation}
    \Delta\phi^{A} = \frac{2l_{A}}{N_{A}} \, ,
\end{equation}
with $A \in \{ 1,2 \}$ and $N_{\rm pix}=N_{1}N_{2}$. For the main numerical ensemble considered in this work, we adopt a square domain with $l_{1}=l_{2}=2f_{\rm s}$ and a grid resolution of $N_{1}=N_{2}=256$, where $f_{\rm s}$ denotes the characteristic field-space scale introduced below. The domain size and grid spacing play different roles: the former limits the longest available wavelengths, while the latter limits the shortest wavelengths that can be represented.

Fourier modes are particularly useful because they separate variations on different field-space scales. A mode must return to the same phase after traversing either periodic direction. Its wave-covector components are therefore
\begin{equation}
    \kappa_{A} = \frac{2\pi j_{A}}{2l_{A}} = \frac{2\pi j_{A}}{N_{A} \Delta\phi^{A}} \, ,
\end{equation}
where $j_{A}$ is an integer. These are wave covectors conjugate to the field coordinates, not the cosmological wavevectors of perturbations in physical space.

On a sampled grid, increasing $j_{A}$ by $N_{A}$ produces the same sampled oscillation, up to an irrelevant choice of Fourier phase origin. We consequently need only $N_{A}$ distinct labels in each direction. For even $N_{A}$, we take
\begin{equation}
    j_{A} \in \left\{ -\frac{N_{A}}{2}, -\frac{N_{A}}{2} + 1, \dots, \frac{N_{A}}{2} - 1 \right\} \, .
\end{equation}
The boundary label represents the largest resolvable frequency along that direction. Its positive and negative frequencies are indistinguishable on the grid, so only one is retained to avoid counting it twice. All remaining nonzero modes then occur in distinct opposite-wavevector pairs.

We use an unnormalized forward Fourier transform and an inverse transform divided by the number of grid points,
\begin{equation}\label{eq:Fourier-conv}
    f(\boldsymbol{\kappa}) = \sum_{\boldsymbol{\phi}} f(\boldsymbol{\phi}) e^{-i \boldsymbol{\kappa} \cdot \boldsymbol{\phi}} \, , \quad f(\boldsymbol{\phi}) = \frac{1}{N_{\rm pix}} \sum_{\boldsymbol{\kappa}} f(\boldsymbol{\kappa}) e^{i \boldsymbol{\kappa} \cdot \boldsymbol{\phi}} \, .
\end{equation}
The sums run over the complete real-space and Fourier grids, respectively. Stating this normalization is essential because it fixes the factors of $N_{\rm pix}$ in the relation between mode amplitudes and real-space variances. Since the potential is real, its nonzero Fourier coefficients satisfy $V_0 (-\boldsymbol{\kappa}) = \bar{V}_{0} (\boldsymbol{\kappa})$. Only one coefficient from each conjugate pair needs to be stored, but the sums below include both members.

Statistical homogeneity makes the Fourier covariance diagonal: different wavevectors have vanishing covariance with the complex conjugates of one another. We specify the variance assigned to each mode through the discrete power spectrum,
\begin{equation}
    \langle V_{0} (\boldsymbol{\kappa}) \bar{V}_{0} (\boldsymbol{\kappa}^{\prime}) \rangle = N_{\rm pix} P(\kappa) \delta_{\boldsymbol{\kappa} \boldsymbol{\kappa}^{\prime}} \, .
\end{equation}
The delta is a Kronecker delta on the Fourier grid. Thus $N_{\mathrm{pix}}P(\boldsymbol{\kappa})$ is the mean-squared magnitude of the corresponding Fourier coefficient. Together with the reality condition, these variances specify the zero-mean Gaussian ensemble.

To see how the spectrum controls the landscape in field space, substitute the inverse transform into the two-point covariance. The diagonal Fourier covariance collapses the double sum to
\begin{equation}
    C(\boldsymbol{\phi}-\boldsymbol{\phi}^{\prime}) = \frac{1}{N_{\rm pix}} \sum_{\boldsymbol{\kappa}} P(\boldsymbol{\kappa}) e^{i \boldsymbol{\kappa}\cdot (\boldsymbol{\phi}-\boldsymbol{\phi}^{\prime})} \, .
\end{equation}
Contributions from opposite wavevectors combine to make this expression real. Slowly varying modes maintain correlations across larger separations, while rapidly varying modes add finer structure. In particular, setting the separation to zero gives the pointwise variance,
\begin{equation}
    \langle V_{0} (\boldsymbol{\phi})^{2} \rangle = C(\mathbf{0}) = \frac{1}{N_{\rm pix}} \sum_{\boldsymbol{\kappa}} P(\boldsymbol{\kappa}) \, .
\end{equation}
This relation will allow us to choose the shape of the spectrum independently of its overall amplitude.

We seek an ensemble containing broad variations of the potential while suppressing fine structure that would make its derivatives sensitive to the grid. We therefore combine a decreasing power law with a Gaussian UV cutoff. Writing $\kappa=|\boldsymbol{\kappa}|=\sqrt{\delta^{AB}\kappa_{A}\kappa_{B}}$, we take
\begin{equation}\label{eq:potential-ps}
    P(\kappa) = \begin{cases}
        \dfrac{1}{\mathcal{N} \kappa^{2\gamma}} \exp \left( -\dfrac{\kappa^{2}}{2\kappa_{\rm c}^{2}} \right) \, , & \kappa > 0 \, , \\
        0 \, , & \kappa = 0 \, .
    \end{cases}
\end{equation}
For the main ensemble considered in this work, we adopt $\gamma=1$ and $\kappa_{\rm c}=20/f_{\rm s}$, with $f_{\rm s}=2.2 \, M_{\rm Pl}$ setting the characteristic scale of the valley construction introduced in subsection \ref{subsec:traj-construction}. 

The power-law factor with $\gamma=1$ corresponds to a scale-invariant spectrum in two-dimensional field space, assigning equal variance per logarithmic interval in wavenumber while favoring long-wavelength modes individually. The Gaussian factor suppresses modes with wavenumbers appreciably above $\kappa_c$. Consequently, $\kappa_c^{-1}$ controls a smoothing scale, with the corresponding Fourier wavelength equal to $2\pi/\kappa_{\rm c}$. It is not, by itself, a complete description of the correlation length: the covariance also depends on the power-law weighting and the finite domain.

We also remove the zero mode, which represents a constant offset of the potential over the numerical domain. Setting its power to zero fixes the spatial average of every realization,
\begin{equation}
    \frac{1}{N_{\rm pix}} V_{0} (\boldsymbol{\kappa}) \big|_{\boldsymbol{\kappa} = \mathbf{0}} = \frac{1}{N_{\rm pix}} \sum_{\boldsymbol{\phi}} V_{0} (\boldsymbol{\phi}) = 0 \, .
\end{equation}
A vanishing ensemble mean does not generally require the spatial average of each realization to vanish. If the numerical domain is regarded as a finite region of a larger random landscape, fluctuations on scales exceeding the domain size can contribute to its mean potential, in analogy with the finite-volume effects discussed in ref.~\cite{Pen_1997}. Here we restrict our ensemble to realizations with vanishing spatial average, rather than introduce additional statistical freedom in the constant component of the potential. This choice is part of our statistical model, since a constant offset leaves the potential derivatives unchanged but contributes to the energy density governing the expansion.

To express subsequent constraint amplitudes relative to a common reference, we normalize the unconstrained field to unit ensemble variance. The preceding expression for $C(\mathbf{0})$ then fixes the normalization, rather than leaving it as an independent parameter:
\begin{equation}
    \mathcal{N} \equiv \frac{1}{N_{\rm pix}} \sum_{\boldsymbol{\kappa} \ne \mathbf{0}} \frac{1}{\kappa^{2\gamma}} \exp \left( -\frac{\kappa^{2}}{2\kappa_{\rm c}^{2}} \right) \, .
\end{equation}
With this choice, $C(\mathbf{0})=1$. Throughout section \ref{sec:GRF_method}, potential values are dimensionless, and the field coordinates $\phi^{A}$ have dimensions of mass and are quoted in units of the reduced Planck mass $M_{\rm Pl}$. The normalization $C(\mathbf{0})=1$ fixes the ensemble variance of the unconstrained potential. The spatial mean square of an individual realization can fluctuate about this value. In section \ref{subsec:inflation} we introduce the energy-density scale that converts the constructed potentials to physical units for the dynamical evolution.

A realization can now be generated by filtering Gaussian white noise. White noise provides the simplest starting point because its grid values are independent and have equal variance,
\begin{equation}
    \langle \eta(\boldsymbol{\phi}) \rangle = 0 \, , \quad \langle \eta(\boldsymbol{\phi}) \eta(\boldsymbol{\phi}^{\prime}) \rangle = \delta_{\boldsymbol{\phi}\boldsymbol{\phi}^{\prime}} \, .
\end{equation}
Its Fourier coefficients contain equal power in every mode. With our transform normalization, their covariance is
\begin{equation}\label{eq:noise-cov}
    \langle \eta (\boldsymbol{\kappa}) \bar{\eta} (\boldsymbol{\kappa}^{\prime}) \rangle = N_{\rm pix} \delta_{\boldsymbol{\kappa} \boldsymbol{\kappa}^{\prime}} \, .
\end{equation}
The factor $N_{\mathrm{pix}}$ arises because the forward transform sums $N_{\mathrm{pix}}$ independent unit-variance contributions. Multiplying each coefficient by the square root of the desired spectrum therefore gives the required mode variance:
\begin{align}\label{eq:unconst-grf}
    V_{0} (\boldsymbol{\kappa}) = \sqrt{P(\kappa)} \, \eta(\boldsymbol{\kappa}) \, .
\end{align}
This operation preserves Gaussianity because it is linear, and it preserves the reality condition because the filter is real and even. An inverse Fourier transform then produces an unconstrained realization with the prescribed covariance.

The same spectrum also determines the statistics of the gradients and Hessian components that will be constrained along the trajectory. No additional stochastic prescription is needed for these quantities. Differentiating a Fourier mode introduces a factor proportional to the corresponding wave-covector component; thus rapid variations contribute more strongly to slopes and curvatures than to potential values. Applying these derivatives to the two arguments of the covariance gives
\begin{equation}
    \left\langle \frac{\partial V_{0} (\boldsymbol{\phi})}{\partial \phi^{A}} \frac{\partial V_{0} (\boldsymbol{\phi}^{\prime})}{\partial \phi^{\prime B}} \right\rangle = \frac{1}{N_{\rm pix}} \sum_{\boldsymbol{\kappa}} \kappa_{A} \kappa_{B} P(\kappa) e^{i \boldsymbol{\kappa} \cdot (\boldsymbol{\phi}-\boldsymbol{\phi}^{\prime})} \, .
\end{equation}
The positive sign follows because differentiating the first and second arguments produces $i\kappa_{A}$ and $-i\kappa_{B}$, respectively. Applying two derivatives at each point similarly yields the Hessian covariance,
\begin{equation}
    \left\langle \frac{\partial^{2} V_{0} (\boldsymbol{\phi})}{\partial \phi^{A} \partial \phi^{B}} \frac{\partial^{2} V_{0} (\boldsymbol{\phi}^{\prime})}{\partial \phi^{\prime C} \partial \phi^{\prime D}} \right\rangle = \frac{1}{N_{\rm pix}} \sum_{\boldsymbol{\kappa}} \kappa_{A} \kappa_{B} \kappa_{C} \kappa_{D} P(\kappa) e^{i \boldsymbol{\kappa} \cdot (\boldsymbol{\phi}-\boldsymbol{\phi}^{\prime})} \, .
\end{equation}
Mixed covariances, including those between potential values and Hessian components, follow by differentiating the same covariance with respect to the required arguments. Consequently, the values and derivatives constitute one jointly Gaussian collection, with correlations fixed by the original spectrum. These correlations are precisely the information needed to impose the constraints consistently.

Finally, we need characteristic amplitudes with which to compare the target potential values, slopes, and curvatures. Evaluating the corresponding covariances at coincident points gives their root-mean-square scales,
\begin{subequations}
    \begin{align}
        \sigma^{2} &\equiv \langle V_{0}^{2} \rangle = 1 \, , \\
        \tau^{2} &\equiv \langle ( \partial_{A} V_{0})^{2}\rangle = \frac{1}{N_{\rm pix}} \sum_{\boldsymbol{\kappa}} \kappa_{A}^{2} P(\kappa) \, , \\
        \nu^{2} &\equiv \langle ( \partial_{A}^{2} V_{0})^{2}\rangle = \frac{1}{N_{\rm pix}} \sum_{\boldsymbol{\kappa}} \kappa_{A}^{4} P(\kappa) \, .
    \end{align}
\end{subequations}
In the amplitude convention of this section, $\sigma$ is dimensionless, while $\tau$ and $\nu$ have units of $M_{\rm Pl}^{-1}$ and $M_{\rm Pl}^{-2}$, respectively, because each derivative is taken with respect to a dimensionful field coordinate. For the square domain and equal grid spacings adopted here, exchanging the two coordinate axes leaves the ensemble unchanged, so either direction gives the same $\tau$ and $\nu$. This equality follows from the discrete symmetry of the square; a finite square Fourier lattice does not possess exact continuous rotational symmetry. Moreover, $\nu$ measures the fluctuation amplitude of a pure second derivative, rather than that of every Hessian component.

The scales $\sigma$, $\tau$, and $\nu$ provide the reference amplitudes for the local targets introduced in subsection \ref{subsec:target-constraints} and for the numerical rescaling used in subsection \ref{subsec:gaussian-cond}. They connect the prescribed valley structure to the natural fluctuations of the surrounding unconstrained landscape.

\subsection{Construction of the inflationary valley geometry}
\label{subsec:traj-construction}

\tour

The geometrical construction of an inflationary valley begins with a curve along which the potential and its derivatives will be prescribed. The objective is to accommodate a long, meandering route within a bounded region of field space, providing room for an extended descending valley without requiring a comparably large separation between its endpoints. Geometry alone does not guarantee prolonged inflation: the potential must also support suitable dynamics, and the actual field trajectory is determined by the equations of motion studied in section \ref{sec:dyn_setup}. The curve constructed here specifies the locations and orientations of the constraints used to shape that potential.

We build the curve in two stages. First, we construct a Hamiltonian path on the graph associated with a hexagonal tiling, where the vertices correspond to cell centers and the edges connect neighboring cells. A Hamiltonian path visits every vertex exactly once, distributing the path throughout the chosen region while avoiding repeated visits to the same site. Second, we use the ordered vertices as control points of a B-spline to construct a smooth curve along which longitudinal and transverse directions can be defined continuously.

The centers of a regular hexagonal tiling form a triangular lattice, with six nearest neighbors arranged at equal angular intervals around each site. To label these centers, we use integer axial coordinates $(p,q)$ along two lattice directions separated by $2\pi/3$. The corresponding Cartesian unit vectors are
\begin{equation}
    \mathbf{e}_{1} = (\cos 0, \sin 0) = (1,0) \, , \quad \mathbf{e}_{2} = \left( \cos \frac{2\pi}{3} , \sin\frac{2\pi}{3} \right) = \left( -\frac{1}{2} , \frac{\sqrt{3}}{2} \right) \, .
\end{equation}
These vectors specify directions, while a separate scale fixes the physical distance between neighboring centers. Taking that distance to be $\ell_{\rm s} \equiv f_{\rm s}/2.5$, we map lattice labels into field space according to
\begin{equation}\label{eq:axial-to-Cartesian}
    \boldsymbol{\psi}(p,q) = \ell_{\rm s} (p \mathbf{e}_{1} + q \mathbf{e}_{2}) \, .
\end{equation}
Here $f_{\rm s}$ is the field-space scale introduced in subsection \ref{subsec:uncnst-grf}. The numerical factor fixes the size of the lattice relative to the periodic domain.

To move between adjacent cells, we must change the axial coordinates so that the Cartesian displacement has length $\ell_{\rm s}$. Since $\mathbf{e}_{1}$, $\mathbf{e}_{2}$, and $\mathbf{e}_{1}+\mathbf{e}_{2}$ all have unit length, the six allowed coordinate increments are
\begin{equation}\label{nn-displacements}
    \mathcal{D} = \{ (1,0), (1,1), (0,1), (-1,0), (-1,-1), (0,-1) \} \, .
\end{equation}
Their images under the Cartesian map point along six directions separated by $\pi/3$. Thus all allowed steps have the same physical length, independently of their direction.

We restrict the construction to a finite hexagonal board centered at the origin. For the coordinate convention above, the minimum number of nearest-neighbor steps needed to reach $(p,q)$ is $r(p,q)=\max(|p|, |q|, |p-q|)$. This expression provides a convenient measure of distance on the lattice: it counts steps rather than Euclidean length. Retaining all sites reachable within $R$ steps therefore gives the board
\begin{equation}
    \mathcal{H}_{R} = \{ (p,q) \in \mathbb{Z}^{2} : \max(|p|, |q|, |p-q|) \le R  \} \, .
\end{equation}
The boundary consists of six sides corresponding to the limiting values of the three axial combinations.

The number of sites determines how many locations the path must visit. The central site corresponds to $r=0$, while the ring at lattice distance $r \ge 1$ contains $6r$ sites. Summing these contributions gives
\begin{equation}
    N_{R} = 1 + \sum_{r=1}^{R} 6r = 1 + 3R (R+1) \, .
\end{equation}
Throughout this work we use $R=2$, giving $19$ sites, as illustrated in the left panel of figure \ref{fig:tour}.

The allowed connections between these sites define a finite graph: its vertices are the cell centers, and its edges connect nearest neighbors. To make explicit which transitions the path may use, we write its edge set as
\begin{equation}
    \mathcal{E}_{R} = \{ \{ \mathbf{h}, \mathbf{h}+\mathbf{d} \} : \mathbf{h} \in \mathcal{H}_{R} , \mathbf{d} \in \mathcal{D} , \mathbf{h}+\mathbf{d} \in \mathcal{H}_{R} \} \, .
\end{equation}
The endpoints are unordered because a geometrical connection can be traversed in either direction.

A Hamiltonian path on this graph can be represented by an ordered sequence of sites $(\mathbf{h}_{1}, \mathbf{h}_{2}, \ldots, \mathbf{h}_{N_{R}})$ satisfying $\mathbf{h}_{i} \ne \mathbf{h}_{j}$ for $i \ne j$ and $\mathbf{h}_{i+1}-\mathbf{h}_{i} \in \mathcal{D}$ for $i=1,\dots,N_{R}-1$. The path visits the entire board at the resolution set by the cell spacing. In this finite construction, “space filling” refers to this coverage of the lattice sites, rather than to a curve passing through every point of a continuous region.\footnote{Hilbert curves \cite{Sagan:1994, Breinholt:1998} provide an alternative choice of space-filling curves for other implementations of the method proposed in this manuscript.}

Because each step has length $\ell_{\rm s}$, the polygonal Hamiltonian path has total length $L_{\rm H} = (N_{\rm R}-1) \ell_{\rm s} = 3R(R+1) \ell_{\rm s}$. By comparison, the diameter of the board is $2R\ell_{\rm s}$. The accumulated path length can therefore exceed the linear extent of the region containing it. This distinction between distance traveled and spatial extent is the geometrical motivation for using a meandering path. The length of the smoothed curve introduced below is calculated separately.

We generate paths using a randomized depth-first search with backtracking \cite{Bitner:1975}. Starting from a randomly chosen site, the algorithm extends the current path to an unvisited neighbor. An unrestricted random choice can leave sites inaccessible later, so candidate moves are initially ranked by how many unvisited neighbors they would leave available. We assign each candidate site $\mathbf{h}$ a heuristic score $S(\mathbf{h}) = N_{\rm free}(\mathbf{h}) + \xi$, where $N_{\rm free}(\mathbf{h})$ denotes the number of unvisited neighbors available from $\mathbf{h}$, and $\xi \sim U(0,\varepsilon)$ is a uniformly distributed random perturbation. We take $\varepsilon=0.35$. Smaller scores are explored preferentially. This follows the idea behind Warnsdorff’s rule, discussed and generalized to Hamiltonian paths by Pohl \cite{Pohl:1967}: sites with fewer remaining connections are visited early, before those connections become unavailable. Since the neighbor count is an integer and $\varepsilon<1$, the random term breaks ties between equal counts without reversing the initial ordering of unequal counts. We then randomly shuffle the three lowest-ranked candidates, or all candidates if fewer than three are available, to introduce further variation among promising moves. The algorithm tries the candidates in this order and continues recursively. If a branch cannot be completed, it removes the last step, restores that site to the unvisited set, and tries the next candidate. The search ends when all sites have been visited.

The implementation also rejects a proposed segment if it intersects an earlier non-adjacent segment. For the exact nearest-neighbor embedding used here, the triangular-lattice edges do not cross away from their endpoints, so a path without repeated vertices is already non-self-intersecting. The explicit intersection test serves as a geometrical consistency check. This property concerns the polygonal path; it does not establish the corresponding property for a subsequently smoothed curve.

For the linear-target ensemble, we generated a catalogue of $1024$ Hamiltonian paths on the $R=2$ board. Each path has a distinct ordered sequence of lattice sites in the fixed board coordinates, although some paths may share the same shape up to orientation. The random choices provide a variety of geometries, but the search procedure does not sample uniformly from all Hamiltonian paths. The catalogue thus defines a geometrical ensemble that is sampled independently of the underlying Gaussian random field. Statistical results based on this catalogue reflect both the distribution of geometries produced by the stated construction and the stochastic freedom retained by the potential for each geometry.

To define a smooth direction along which to impose derivative constraints, we replace the polygonal path, whose tangent jumps at the vertices, by a B-spline curve of degree $p$. Using the ordered Cartesian positions $\boldsymbol{\psi}_{i}=\boldsymbol{\psi} (\mathbf{h}_{i})$ as control points, we write 
\begin{equation}
    \boldsymbol{\zeta}(\lambda) = \sum_{i=1}^{N_{R}} B_{i,p} (\lambda) \boldsymbol{\psi}_{i} \, ,
\end{equation}
with $0 \le \lambda \le 1$, where $B_{i,p}$ are the degree-$p$ B-spline basis functions. Their local support allows neighboring control points to determine the local shape of the curve. We use uniformly spaced simple interior knots and endpoint knots of multiplicity $p+1$: the former provide continuity of derivatives through order $p-1$, while the latter clamp the curve to its first and last control points. Interior control points guide the shape without generally lying on the curve. For spline degrees $p$ close to the maximum value of $18$ for the $19$ control points used here, some of the $1024$ Hamiltonian paths yield smooth curves that nearly intersect themselves. In these cases, portions of the curve that are widely separated along its arc length pass close together in field space. This geometry is problematic for constructing an inflationary valley because the potential must accommodate the drop prescribed along the intervening arc over a short field-space distance. In this work we choose $p=3$, yielding a cubic B-spline with continuous first and second derivatives that rounds the polygonal corners and, wherever its tangent is nonzero, provides a continuously varying tangent--normal frame for the subsequent constraints.

The B-spline weights are nonnegative and sum to unity on the parameter interval, so the curve lies within the convex hull of its control points. For $R=2$, every control point lies within distance $2\ell_{\rm s} = 0.8 f_{\rm s}$ of the origin. The smoothed curve therefore remains well inside the periodic field-space domain $[-2f_{\rm s},2f_{\rm s}]^{2}$. This containment follows from the convex hull property; it does not require an assumption that the spline closely follows every polygonal segment. Figure \ref{fig:tour} shows an example of the polygonal path and its smoothed counterpart.

The spline parameter $\lambda$ controls how the curve is evaluated, but equal increments of $\lambda$ generally correspond to unequal distances in field space. Using it directly to place constraints would therefore produce an uneven sampling density determined partly by the parametrization. To distribute the constraints according to physical distance along the curve, we first compute the accumulated arc length,
\begin{equation}\label{eq:curve-length}
    \ell(\lambda) = \int_{0}^{\lambda} \left| \frac{\mathrm{d}\boldsymbol{\zeta}}{\mathrm{d}u} \right| \mathrm{d}u \, , \quad L = \ell(1) \, .
\end{equation}
The integrand is the distance traveled per unit parameter, so integrating it measures the actual length of the curve from its initial point. The total length $L$ refers to the spline and need not equal $L_{\rm H}$.

We then parametrize the curve by the fraction of its total arc length,
\begin{equation}
    s = \frac{\ell(\lambda)}{L} \, , \quad \boldsymbol{\gamma} (s) = \boldsymbol{\zeta} \circ \lambda(s) \, ,
\end{equation}
with $0 \le s \le 1$, where $\lambda(s)$ is the inverse of the normalized arc-length map. For a regular curve, the normalized arc-length map is strictly increasing and therefore invertible. Numerically, the arc-length integral and its inverse are evaluated approximately, so the uniformity of the resulting sampling is limited by the accuracy of this reparametrization.

This choice has a useful geometrical consequence: a change $\mathrm{d}s$ always corresponds to a field-space distance $L\,\mathrm{d}s$. The forward unit tangent can therefore be obtained directly from the arc-length-parametrized curve. Rotating it counterclockwise by $\pi/2$ supplies a consistent transverse direction,
\begin{equation}\label{eq:tangent-normal}
    \mathbf{T}(s) \equiv \frac{1}{L} \frac{\mathrm{d} \boldsymbol{\gamma}}{\mathrm{d} s} = \frac{\mathrm{d}\boldsymbol{\zeta} / \mathrm{d}\lambda}{|\mathrm{d}\boldsymbol{\zeta} / \mathrm{d}\lambda|} \Bigg|_{\lambda = \lambda(s)} \, , \quad \mathbf{N}(s) = (-T^{2}(s) , T^{1}(s)) \, .
\end{equation}
The vectors $\mathbf{T}$ and $\mathbf{N}$ form an orthonormal frame along the curve. The fixed rotation convention defines the normal even where the curve has zero curvature. This frame allows the next section to distinguish the desired downhill slope along the curve from the gradient and curvature transverse to it.

Finally, we place $N_\gamma=64$ constraint locations at equally spaced values of normalized arc length, including both endpoints,
\begin{equation}
    s_{i} = \frac{i-1}{N_{\gamma}-1} \, , \quad \boldsymbol{\gamma}_{i} \equiv \boldsymbol{\gamma}(s_{i}) \, , \quad i = 1, 2, \dots, N_{\gamma} \, .
\end{equation}
The arc-length separation between successive locations is consequently $L/(N_{\gamma}-1)=L/63$; their straight-line separation can be smaller where the curve bends. At each location, we also evaluate $\mathbf{T}_{i}=\mathbf{T}(s_{i})$ and $\mathbf{N}_{i}=\mathbf{N}(s_i)$. These positions and frames supply the geometrical data needed to prescribe the local potential, gradient, and Hessian in subsection \ref{subsec:target-constraints}.

The constraints are imposed at these discrete locations, rather than continuously along the entire curve. The curve organizes the intended valley geometry, while the constrained random potential and its subsequent dynamical evolution determine how the fields actually move between the sampling points.

\subsection{Target potential and derivative constraints}
\label{subsec:target-constraints}

Having specified the constraint locations and their tangent--normal frames, we now prescribe the local shape of the potential. Our aim is to arrange a sequence of descending, transversely confining regions along the curve. Potential values determine the overall decrease along this sequence, gradients specify the local downhill direction, and Hessian components control the curvature around each sampling point. Together, these conditions shape a prospective inflationary valley while leaving the surrounding potential to be supplied by the constrained Gaussian ensemble.

We first state the targets as ideal pointwise conditions. Their numerical implementation uses the linear sampling functionals introduced in subsections \ref{subsec:sampling-operator} and \ref{subsec:samp-funcs}, which approximate these values and derivatives at locations that generally lie between grid points.

To prescribe a steady decrease without introducing additional structure into the longitudinal profile, we choose a potential that is linear in normalized arc length,
\begin{equation}\label{eq:target-potential}
    V_{\rm target} (s) = 3\sigma (1-s) \, , \quad V(\boldsymbol{\gamma}_{i}) = 3\sigma (1-s_{i}) \, .
\end{equation}
Here $\sigma$ is the root-mean-square amplitude of the unconstrained potential defined in subsection \ref{subsec:uncnst-grf}. Expressing the target in units of $\sigma$ specifies its size relative to the fluctuations of the original ensemble. The chosen profile decreases from $3\sigma$ at the first sampling point to zero at the last. The factor of three and the endpoint value are parameters of the construction. In particular, the vanishing potential at the endpoint does not identify a vacuum or prescribe the dynamical end of inflation.

The slope relevant to the field equations is the change in potential per unit field-space distance, rather than per unit dimensionless parameter. Since physical arc length and normalized arc length are related by $\ell=Ls$, the desired longitudinal slope is
\begin{equation}
    \frac{\mathrm{d}V_{\rm target}}{\mathrm{d}\ell} = \frac{1}{L} \frac{\mathrm{d}V_{\rm target}}{\mathrm{d}s} = - \frac{3\sigma}{L} \, .
\end{equation}
Thus the same total potential drop is distributed over the full length of the curve: increasing that length reduces the prescribed slope. This is how the meandering geometry enters the local potential design.

At each sampling point, we align the gradient with the tangent and require its normal component to vanish,
\begin{equation}
    T_{i}^{A} \partial_{A} V (\boldsymbol{\gamma}_{i}) = -\frac{3\sigma}{L} \, , \quad N_{i}^{A} \partial_{A} V (\boldsymbol{\gamma}_{i}) = 0 \, .
\end{equation}
Repeated field-space indices are summed. The first condition makes the potential decrease in the direction of increasing $s$, so the potential force points forward along the tangent at the sampling point. The second ensures that the potential is stationary with respect to infinitesimal displacements along the normal direction at the sampling point. It does not yet ensure transverse confinement: a vanishing normal gradient can occur at either a minimum or a maximum of the transverse profile. The normal curvature must therefore also be specified.

We choose a positive transverse curvature, together with vanishing tangential and mixed Hessian components,
\begin{subequations}
    \begin{align}
        T_{i}^{A} T_{i}^{B} \partial_{A} \partial_{B} V (\boldsymbol{\gamma}_{i}) &= 0 \, , \\
        T_{i}^{A} N_{i}^{B} \partial_{A} \partial_{B} V (\boldsymbol{\gamma}_{i}) &= 0 \, , \label{eq:hessian-target-b} \\
        N_{i}^{A} N_{i}^{B} \partial_{A} \partial_{B} V (\boldsymbol{\gamma}_{i}) &= m_{\perp}^{2} \, .
    \end{align}
\end{subequations}
These three choices have distinct local purposes. The first removes the quadratic variation along the straight tangent direction, giving a locally linear downhill profile. The second removes the quadratic cross term between tangential and normal displacements, making these directions principal axes of the Hessian at the constraint point. The third makes the transverse stationary point a local minimum along the normal line. The vanishing mixed component is an additional modeling choice; it is not implied by the vanishing normal gradient at an isolated point.

To express the strength of transverse confinement relative to the natural curvature fluctuations of the ensemble, we set $m_{\perp}^{2} = 1.92 \, \nu$. The quantity $\nu$, defined in subsection \ref{subsec:uncnst-grf}, is the root-mean-square amplitude of a pure second derivative of the unconstrained potential. Thus, $m_{\perp}^{2}$ denotes the prescribed transverse curvature in the normalization of section \ref{sec:GRF_method} and has units of $M_{\rm Pl}^{-2}$. Multiplication by the energy-density scale introduced in section \ref{subsec:inflation} gives the corresponding transverse Hessian target in physical units of $M_{\rm Pl}^{2}$. This choice prescribes a positive transverse curvature comparable in magnitude to the characteristic curvature fluctuations and holds it fixed across the sampling locations. The numerical coefficient specifies the adopted confinement strength. Because we prescribe a fixed positive value, rather than impose a curvature inequality, this condition remains a linear equality in the potential and can be incorporated directly into Gaussian conditioning.

The local shape implied by these targets can be seen by displacing the field from a sampling point in its fixed tangent--normal frame, $\delta\boldsymbol{\phi} = \mathbf{T}_{i} \delta\ell + \mathbf{N}_{i} \delta n$. Here $\delta\ell$ and $\delta n$ are the displacement components along the tangent and normal directions at $\boldsymbol{\gamma}_i$, respectively. In particular, a finite tangent displacement does not follow the curved trajectory. Substituting the prescribed value, gradient, and Hessian into the Taylor expansion gives
\begin{equation}
    V(\boldsymbol{\gamma}_{i} + \mathbf{T}_{i} \delta \ell + \mathbf{N}_{i} \delta n) = 3 \sigma (1-s_{i}) - \frac{3\sigma}{L} \delta\ell + \frac{1}{2} m_{\perp}^{2} \delta n^{2} + \mathcal{O} \left( \left| \delta\boldsymbol{\phi} \right|^{3} \right) \, .
\end{equation}
The linear term produces the downhill slope, while the positive quadratic term raises the potential on either side of the local minimum along the normal direction. Consequently, a small normal displacement produces a restoring potential force to leading order. The omitted terms describe departures from this simple local shape; their values are determined by the realized potential and are not fixed explicitly by the six targets at that point.

The restriction to discrete sampling points is essential. Conditions that can be prescribed separately at finitely many locations need not remain compatible if required to hold continuously along a curved line. In particular, the normal direction rotates as one moves along the curve. To account for this rotation, let $\mathcal K(\ell)$ denote its signed curvature, defined by
\begin{equation}\label{eq:signed-curvature}
    \frac{\mathrm{d}\mathbf{T}}{\mathrm{d}\ell} = \mathcal{K} \mathbf{N} \, , \quad \frac{\mathrm{d}\mathbf{N}}{\mathrm{d}\ell} = - \mathcal{K} \mathbf{T} \, .
\end{equation}
If the normal-gradient condition were imposed everywhere along the curve, differentiating it with respect to arc length would require
\begin{equation}\label{eq:normal-gradient-cond}
    0 = \frac{\mathrm{d}}{\mathrm{d}\ell} (N^{A} \partial_{A} V) = - \mathcal{K} T^{A} \partial_{A} V + N^{A} T^{B} \partial_{A} \partial_{B} V \, .
\end{equation}
The first term arises from the rotation of the normal, and the second from the variation of the gradient along the curve. For the prescribed nonzero longitudinal slope, this identity would give
\begin{equation}
    N^A T^B\partial_{A} \partial_{B} V = -\frac{3\sigma}{L} \mathcal K \, .
\end{equation}
A continuously descending curved valley therefore generally requires a nonzero mixed Hessian component. Our vanishing mixed Hessian component \eqref{eq:hessian-target-b} must consequently be understood as a local prescription at the sampled points. Between them, the potential and its derivatives are free to depart from the target profile. Increasing the sampling density would not make the stated targets mutually compatible as continuous constraints along a curved trajectory.

There are six scalar conditions at each location: one potential value, two gradient components, and three independent components of the symmetric Hessian. With $N_{\gamma}=64$, this gives $6N_{\gamma}=384$ scalar targets. Once the locations and frames are fixed, all of these quantities are linear functionals of the potential, allowing their correlations to be handled jointly by the conditioning procedure in subsection \ref{subsec:gaussian-cond}.

The construction thus prescribes local descending and confining structure without fixing the dynamical trajectory. Whether these regions support sustained inflation, how closely the fields follow the constraint curve, and how strongly the motion turns remain questions for the subsequent dynamical evolution.

\subsection{Local off-grid sampling operator}
\label{subsec:sampling-operator}

\cnstloc

The constraint locations are determined by the geometry of the curve and generally do not coincide with points of the numerical grid. We therefore need a prescription for evaluating the potential and its derivatives at these locations from the available grid data. To remain compatible with Gaussian conditioning, this prescription should be linear in the sampled field: its weights may depend on the location and grid geometry, but not on the particular realization. We construct such an operator by fitting a quadratic polynomial locally and evaluating it at the constraint point. This follows the local polynomial least-squares principle underlying Savitzky--Golay methods \cite{Savitzky:1964}.

For each constraint location $\boldsymbol{\gamma}_{i}$, we select a $5 \times 5$ window centered on the nearest grid point. Denoting its $25$ grid locations by $\Omega_i \equiv \{\boldsymbol{\phi}_1, \boldsymbol{\phi}_2, \dots, \boldsymbol{\phi}_{25}\}$, we describe their positions relative to the desired evaluation point through the offsets $\Delta\boldsymbol{\phi}_{p} \equiv \boldsymbol{\phi}_{p} - \boldsymbol{\gamma}_{i} = (\Delta\phi_{p}^{1}, \Delta\phi_{p}^{2})$, with $p = 1, 2, \dots, 25$. The window locations and offsets depend on $i$, although this dependence is suppressed in their notation. Measuring offsets from $\boldsymbol{\gamma}_{i}$ makes the constant term of a local polynomial equal to its value at the point where the constraint is to be imposed.

A constant approximation would neglect the local slope, while a linear approximation would neglect curvature. We therefore retain all terms through quadratic order and approximate a smooth scalar field $f$ within the window by
\begin{equation}
    f(\boldsymbol{\gamma}_{i} + \Delta \boldsymbol{\phi}_{p}) \simeq q_{i} (\Delta\boldsymbol{\phi}_{p}) = a_{0} + a_{A} \Delta \phi_{p}^{A} + \frac{1}{2} a_{AB} \Delta\phi_{p}^{A} \Delta\phi_{p}^{B}  \, ,
\end{equation}
with $a_{AB}=a_{BA}$. Repeated field-space indices are summed. In two dimensions, this polynomial has six independent coefficients: one constant, two linear coefficients, and three quadratic coefficients. If it were the exact second-order Taylor polynomial, these coefficients would correspond to the value, gradient components, and Hessian components of $f$ at $\boldsymbol{\gamma}_{i}$. Here they are instead determined by fitting the neighboring grid values, so they should initially be understood as polynomial coefficients rather than exact derivatives of $f$.

To express the fit as a linear system, we collect the known grid values and the unknown coefficients into vectors,
\begin{equation}
    \mathbf{f}_{i} \equiv \begin{pmatrix}
        f(\boldsymbol{\phi}_{1}) \\
        f(\boldsymbol{\phi}_{2}) \\
        \vdots \\
        f(\boldsymbol{\phi}_{25})
    \end{pmatrix} \, , \quad
    \mathbf{a}_{i} \equiv \begin{pmatrix}
        a_{0} \\
        a_{1} \\
        a_{2} \\
        a_{11} \\
        a_{12} \\
        a_{22}
    \end{pmatrix} \, .
\end{equation}
To evaluate the polynomial at all window points simultaneously, we collect the factors multiplying its six coefficients into a matrix whose $p$-th column corresponds to the offset $\Delta\boldsymbol{\phi}_{p}$:
\begin{equation}
    \mathbf{B}_{i} \equiv \begin{pmatrix}
        1 & 1 & \cdots & 1 \\
        \Delta \phi^{1}_{1} & \Delta \phi^{1}_{2} & \cdots & \Delta \phi^{1}_{25} \\
        \Delta \phi^{2}_{1} & \Delta \phi^{2}_{2} & \cdots & \Delta \phi^{2}_{25} \\
        \frac{1}{2} (\Delta \phi^{1}_{1})^{2} & \frac{1}{2} (\Delta \phi^{1}_{2})^{2} & \cdots & \frac{1}{2} (\Delta \phi^{1}_{25})^{2} \\
        \Delta \phi^{1}_{1} \Delta \phi^{2}_{1} & \Delta \phi^{1}_{2} \Delta \phi^{2}_{2} & \cdots & \Delta \phi^{1}_{25} \Delta \phi^{2}_{25} \\
        \frac{1}{2} (\Delta \phi^{2}_{1})^{2} & \frac{1}{2} (\Delta \phi^{2}_{2})^{2} & \cdots & \frac{1}{2} (\Delta \phi^{2}_{25})^{2} \\
    \end{pmatrix} \, .
\end{equation}
The mixed term has no factor of $1/2$ because the two equal contributions involving $a_{12}$ and $a_{21}$ combine in the quadratic expansion. The matrix $\mathbf{B}_{i}$ has dimensions $6 \times 25$, and the predicted values at all window points are therefore $\mathbf{B}_{i}^{\intercal} \mathbf{a}_{i}$.

For a general smooth field, one quadratic polynomial cannot reproduce all $25$ values exactly. We determine its six coefficients by minimizing the total squared discrepancy, assigning equal weight to each grid point,
\begin{equation}
    J_{i} (\mathbf{a}_{i}) = (\mathbf{B}_{i}^{\intercal} \mathbf{a}_{i} - \mathbf{f}_{i})^{\intercal} (\mathbf{B}_{i}^{\intercal} \mathbf{a}_{i} - \mathbf{f}_{i}) \, .
\end{equation}
This is a deterministic local approximation applied to each field realization. The covariance of the random ensemble enters separately when the constraints are imposed.

Requiring the gradient of $J_{i}$ with respect to the coefficients to vanish gives the normal equations, $\mathbf{B}_{i} \mathbf{B}_{i}^{\intercal} \mathbf{a}_{i} = \mathbf{B}_{i} \mathbf{f}_{i}$. The fit is unique when the six polynomial basis functions are linearly independent on the selected points, equivalently when $\boldsymbol{B}_{i}$ has full row rank. This holds for the complete $5 \times 5$ Cartesian window used here. Under this condition, the coefficients are linear combinations of the grid values,
\begin{equation}
    \mathbf{a}_{i} = \mathbf{C}_{i} \mathbf{f}_{i} \, , \quad \text{with} \quad \mathbf{C}_{i} \equiv (\mathbf{B}_{i} \mathbf{B}_{i}^{\intercal})^{-1} \mathbf{B}_{i} \in \mathbb{R}^{6 \times 25}\,.
\end{equation}
To sample the field value, only the constant coefficient is needed: at the constraint location the offset vanishes, so $q_{i}(\mathbf{0})=a_{0}$. We extract this coefficient using the vector $\mathbf{e}_{0}=(1,0,0,0,0,0)^{\intercal}$. The corresponding row of $\mathbf{C}_{i}$ supplies the sampling weights, $\mathbf{w}_{i}^{\intercal} \equiv \mathbf{e}_{0}^{\intercal} \mathbf{C}_{i}$. The resulting sampling functional is
\begin{equation}\label{eq:samp-func}
    \mathcal{S}_{i} [f] \equiv \mathbf{w}_{i}^{\intercal} \mathbf{f}_{i} = \sum_{p=1}^{25} w_{ip} f(\boldsymbol{\phi}_{p}) \, ,
\end{equation}
which evaluates the fitted polynomial at $\boldsymbol{\gamma}_{i}$, providing an approximation to $f(\boldsymbol{\gamma}_{i})$. Once the location and window are fixed, the weights can be computed once and reused for every realization. Their independence from the sampled values makes $\mathcal{S}_i$ a linear functional, as required for the conditioning procedure.

Figure \ref{fig:cnst-loc} summarizes this construction, showing the off-grid sampling geometry alongside the resulting weights, each displayed at the position of its associated grid node. The accuracy of this construction follows from the functions it reproduces exactly. If $f$ is any polynomial of total degree at most two, it belongs to the fitted polynomial space and the least-squares residual vanishes. Uniqueness then ensures that the fit recovers that polynomial, including its value at the constraint point. Equivalently, the weights satisfy
\begin{equation}
    \sum_{p=1}^{25} w_{ip} = 1 \, , \quad \sum_{p=1}^{25} w_{ip} \Delta\phi_{p}^{A} = 0 \, , \quad \quad \sum_{p=1}^{25} w_{ip} \Delta\phi_{p}^{A} \Delta\phi_{p}^{B} = 0 \, ,
\end{equation}
for each $A,B \in \{1,2\}$. The first identity preserves a constant field. The second cancels the contribution of a local linear variation to the estimated value at the origin of the offsets. The third does the same for quadratic variations. These moment conditions explain why the weighted sum reproduces the value of any quadratic polynomial at the constraint location, even though the sampled grid points need not coincide with it.

For a general smooth field, the sampling error comes from the terms beyond quadratic order in its local Taylor expansion. The moment conditions cancel the contributions from the linear and quadratic terms, leaving an error controlled by third and higher derivatives across the window. The approximation is therefore accurate when the field varies sufficiently smoothly over the selected grid points. The spectral cutoff introduced in subsection \ref{subsec:uncnst-grf} suppresses short-wavelength structure and helps meet this requirement, although the accuracy must still be assessed at the chosen grid resolution.

The same value-sampling operator is used for the derivative constraints. In our implementation, the first and second derivatives are computed on the grid by spectral differentiation, after which the weights are applied to those derivative fields,
\begin{equation}
    \mathcal{S}_{i} [\partial_{A}f] = \sum_{p=1}^{25} w_{ip} \partial_{A} f(\boldsymbol{\phi}_{p}) \, , \quad \mathcal{S}_{i} [\partial_{A}\partial_{B}f] = \sum_{p=1}^{25} w_{ip} \partial_{A} \partial_{B} f(\boldsymbol{\phi}_{p}) \, .
\end{equation}
These quantities approximate the corresponding derivatives at $\boldsymbol{\gamma}_{i}$. They are not obtained from the linear and quadratic coefficients of a fit to the original field values. The error argument applies separately to each sampled derivative field; for example, sampling a Hessian component involves third derivatives of that component, hence derivatives of the original field through fifth order.

The numerical constraints are consequently imposed on these discrete linear functionals. Satisfying them exactly does not make the associated continuum point values exact: that correspondence is limited by the sampling error. Subsection \ref{subsec:samp-funcs} expresses the functionals in Fourier space so that their covariances can be calculated consistently with the Gaussian ensemble.

\subsection{Fourier representation of the sampling functionals}
\label{subsec:samp-funcs}

The sampling operator constructed in subsection \ref{subsec:sampling-operator} expresses each constraint as a linear combination of grid values. To calculate the correlations between these constraints, it is useful to express their action on the Fourier modes of the field, whose covariance is specified directly by the power spectrum. This representation combines the local sampling weights and the derivative operators into a single set of Fourier kernels.

We first write the local weighted sum as a sum over the complete numerical grid. For the constraint location $\boldsymbol{\gamma}_{i}$, we extend the $25$ sampling weights by assigning zero weight to every point outside its window,
\begin{equation}
    w_{i}(\boldsymbol{\phi}) = \begin{cases}
        w_{ip} \, , & \boldsymbol{\phi} = \boldsymbol{\phi}_{p} \in \Omega_{i} \, , \\
        0      \, , & \boldsymbol{\phi} \notin \Omega_{i} \, .
    \end{cases}
\end{equation}
This extension leaves the sampling operator unchanged, but allows it to be written in the same grid notation as the Fourier transform,
\begin{equation}\label{eq:samp-op}
    \mathcal{S}_{i} [f] = \sum_{\boldsymbol{\phi}} w_{i} (\boldsymbol{\phi}) f (\boldsymbol{\phi}) \, .
\end{equation}
To determine how this operator samples each Fourier mode, we take the transform of the weight function using the convention of subsection \ref{subsec:uncnst-grf},
\begin{equation}
    w_{i}(\boldsymbol{\kappa}) = \sum_{\boldsymbol{\phi}} w_{i}(\boldsymbol{\phi}) e^{-i \boldsymbol{\kappa} \cdot \boldsymbol{\phi}} = \sum_{p=1}^{25} w_{ip} e^{-i \boldsymbol{\kappa} \cdot \boldsymbol{\phi}_{p}} \, .
\end{equation}
The same symbol denotes the weights in real and Fourier space, distinguished by their arguments. The second equality follows because the weights vanish outside the sampling window. Thus their Fourier representation can be obtained directly from the local weights and grid positions.

Substituting the inverse Fourier expansion of $f$ into the sampling operator \eqref{eq:samp-op} gives
\begin{equation}\label{eq:samp-operator}
    \mathcal{S}_{i} [f] = \frac{1}{N_{\rm pix}} \sum_{\boldsymbol{\kappa}} f(\boldsymbol{\kappa}) \sum_{\boldsymbol{\phi}} w_{i} (\boldsymbol{\phi}) e^{i \boldsymbol{\kappa} \cdot \boldsymbol{\phi}} = \frac{1}{N_{\rm pix}} \sum_{\boldsymbol{\kappa}} \bar{w}_{i} (\boldsymbol{\kappa}) f (\boldsymbol{\kappa}) \, .
\end{equation}
The complex conjugate appears because the inverse transform has a positive phase, whereas the forward transform defining $w_i(\boldsymbol{\kappa})$ has a negative phase. The weights in real space are real, so conjugating their transform reverses precisely this sign. The factor $N_{\rm pix}^{-1}$ comes from the inverse-transform normalization adopted in subsection \ref{subsec:uncnst-grf}. All Fourier sums here run over the full discrete mode lattice.

This expression identifies the response of the sampler to each Fourier mode. The response is determined by the actual local weights, so the Fourier representation preserves the sampling prescription of subsection \ref{subsec:sampling-operator} exactly. Its approximation to a continuum point evaluation remains a separate issue.

The derivative constraints follow from the same construction. With the spectral differentiation convention of subsection \ref{subsec:uncnst-grf}, a first derivative multiplies a Fourier coefficient by $i\kappa_{A}$, while a second derivative multiplies it by $-\kappa_{A} \kappa_{B}$. Applying the sampling operator to the resulting derivative fields therefore gives
\begin{equation}
    \mathcal{S}_{i} [\partial_{A}f] = \frac{1}{N_{\rm pix}} \sum_{\boldsymbol{\kappa}} i\kappa_{A} \bar{w}_{i} (\boldsymbol{\kappa}) f (\boldsymbol{\kappa}) \, , \quad \mathcal{S}_{i} [\partial_{A}\partial_{B}f] = - \frac{1}{N_{\rm pix}} \sum_{\boldsymbol{\kappa}} \kappa_{A} \kappa_{B} \bar{w}_{i} (\boldsymbol{\kappa}) f (\boldsymbol{\kappa}) \, .
\end{equation}
Thus the value, gradient, and Hessian samples differ only by their Fourier derivative factors. No additional spatial sampling weights are required.

At each constraint location, subsection \ref{subsec:target-constraints} prescribes six quantities: the potential value, the tangential and normal gradient components, and the three independent Hessian components in the same frame. To treat their correlations together, we collect the corresponding sampling functionals into the vector
\begin{equation}\label{eq:lin-funcs}
    \boldsymbol{\mathcal{I}}_{i} [f] \equiv 
    \begin{pmatrix}
        \mathcal{S}_{i} [f] \\
        T_{i}^{A} \mathcal{S}_{i} [\partial_{A} f] \\
        N_{i}^{A} \mathcal{S}_{i} [\partial_{A} f] \\
        T_{i}^{A} T_{i}^{B} \mathcal{S}_{i} [\partial_{A} \partial_{B} f] \\
        T_{i}^{A} N_{i}^{B} \mathcal{S}_{i} [\partial_{A} \partial_{B} f] \\
        N_{i}^{A} N_{i}^{B} \mathcal{S}_{i} [\partial_{A} \partial_{B} f]
    \end{pmatrix} \in \mathbb{R}^{6}
    \, .
\end{equation}
Repeated field-space indices are summed. The vectors $\mathbf{T}_{i}$ and $\mathbf{N}_{i}$ are fixed by the geometry at $\boldsymbol{\gamma}_{i}$ and are held fixed when applying the sampling operator. In particular, the Hessian entries are projections of the Cartesian second derivatives; they do not involve differentiating the rotating tangent--normal frame along the curve.

Substituting the Fourier expressions above shows that all six quantities can be obtained from one vector-valued kernel. Keeping the same conjugation convention as for the scalar weights, we write
\begin{equation}
    \boldsymbol{\mathcal{I}}_{i} [f] = \frac{1}{N_{\rm pix}} \sum_{\boldsymbol{\kappa}} \bar{\mathbf{H}}_{i} (\boldsymbol{\kappa}) f (\boldsymbol{\kappa}) \, ,
\end{equation}
where the kernel is
\begin{equation}\label{eq:rescaled-kernels}
    \mathbf{H}_{i} (\boldsymbol{\kappa}) \equiv
    w_{i} (\boldsymbol{\kappa})
    \begin{pmatrix}
        1 \\
        - i T_{i}^{A} \kappa_{A} \\
        - i N_{i}^{A} \kappa_{A} \\
        - (T_{i}^{A} \kappa_{A})^{2} \\
        - T_{i}^{A} N_{i}^{B} \kappa_{A} \kappa_{B} \\
        - (N_{i}^{A} \kappa_{A})^{2}
    \end{pmatrix} \in \mathbb{C}^{6}
    \, .
\end{equation}
The first entry describes value sampling. The next two include the wave-covector components along the tangent and normal, and the final three contain the corresponding products needed for the Hessian projections. The first-derivative entries contain $-i$ because the sampling formula uses $\bar{\mathbf{H}}_{i}$; conjugation restores the $+i$ required by differentiation. The second-derivative factors are real and retain their negative signs.

To impose the constraints at all locations simultaneously, we stack these local vectors in the same order,
\begin{equation}
    \boldsymbol{\mathcal{I}} [f] \equiv 
    \begin{pmatrix}
        \boldsymbol{\mathcal{I}}_{1} [f] \\ \boldsymbol{\mathcal{I}}_{2} [f] \\ \vdots \\ \boldsymbol{\mathcal{I}}_{N_{\gamma}} [f]
    \end{pmatrix} \in \mathbb{R}^{6N_{\gamma}}
    \, , \quad
    \mathbf{H} (\boldsymbol{\kappa}) \equiv
    \begin{pmatrix}
        \mathbf{H}_{1} (\boldsymbol{\kappa}) \\ \mathbf{H}_{2} (\boldsymbol{\kappa}) \\ \vdots \\ \mathbf{H}_{N_{\gamma}} (\boldsymbol{\kappa}) 
    \end{pmatrix} \in \mathbb{C}^{6N_{\gamma}} \, .
\end{equation}
The complete set of sampled quantities for an unconstrained realization is consequently
\begin{equation}\label{eq:unconst-samples}
    \boldsymbol{\mathcal{I}} [V_{0}] = \frac{1}{N_{\rm pix}} \sum_{\boldsymbol{\kappa}} \bar{\mathbf{H}} (\boldsymbol{\kappa}) V_{0} (\boldsymbol{\kappa}) \, .
\end{equation}
Although the Fourier coefficients and kernels are complex, their opposite-wavevector contributions combine to give a real constraint vector, consistently with the real-space construction.

The kernel $\mathbf{H}$ contains the sampling locations, local weights, frame orientations, and derivative factors. Once these geometrical data are fixed, it is independent of the random realization. The power spectrum then supplies the statistical information needed to calculate the joint covariance of the sampled quantities, which is the starting point for Gaussian conditioning in subsection \ref{subsec:gaussian-cond}.

\subsection{Construction of constrained realizations}
\label{subsec:gaussian-cond}

\grf

Having expressed the constraints as linear functionals of the potential, we now seek realizations that satisfy their prescribed values while retaining the statistical fluctuations allowed by the Gaussian ensemble. Throughout this construction, the curve, its local frames, and the sampling operators are held fixed. Conditioning therefore changes the probability distribution of the potential for a given constraint geometry.

Let $V_{0}$ be an unconstrained realization of the zero-mean Gaussian field introduced in subsection \ref{subsec:uncnst-grf}. At each sampling location, the six constraints specify the potential value, the two gradient components, and the three independent Hessian components in the local frame. We collect their desired values in the same order as the corresponding functionals:
\begin{equation}
    \mathbf{c} \equiv \begin{pmatrix}
        \mathbf{c}_{1} \\ \mathbf{c}_{2} \\ \vdots \\ \mathbf{c}_{N_{\gamma}}
    \end{pmatrix} \in \mathbb{R}^{6N_{\gamma}}
    \, , \quad \text{with} \quad
    \mathbf{c}_{i} \equiv 
    \begin{pmatrix}
        3 \sigma (1-s_{i}) \\
        -3 \sigma/L \\
        0 \\
        0 \\
        0 \\
        m_{\perp}^{2}
    \end{pmatrix} \in \mathbb{R}^{6} \, .
\end{equation}
The unconstrained realization generally fails to satisfy these conditions. The correction must therefore account for the difference between the prescribed values and those measured in that realization,
\begin{equation}\label{eq:constraint-residue}
    \boldsymbol{\rho} \equiv \mathbf{c} - \boldsymbol{\mathcal{I}}[V_{0}] \, .
\end{equation}
Because the functionals are linear, adding a field whose constraint values equal $\boldsymbol{\rho}$ will enforce the targets. This requirement alone, however, does not determine how to construct that field while preserving the correct conditional statistics.

The necessary information comes from the covariance of the unconstrained ensemble. In particular, the constraints fluctuate together: measurements at nearby locations, or measurements involving related derivatives, need not be independent. Their joint covariance is
\begin{equation}\label{eq:joint-covvariance}
    \boldsymbol{\Xi} \equiv \langle \boldsymbol{\mathcal{I}} [V_{0}] \boldsymbol{\mathcal{I}} [V_{0}]^{\intercal} \rangle = \frac{1}{N_{\rm pix}} \sum_{\boldsymbol{\kappa}} P(\kappa) \bar{\mathbf{H}} (\boldsymbol{\kappa}) \mathbf{H} (\boldsymbol{\kappa})^{\intercal} \, .
\end{equation}
Here and below, the sums include the full discrete Fourier lattice. The diagonal entries describe the variance of each constraint, while the off-diagonal entries describe their correlations. Although its Fourier representation contains complex quantities, $\boldsymbol{\Xi}$ is real and symmetric because the constraint values are real. We assume that the functionals are linearly independent on the modes with nonzero power, so that $\boldsymbol{\Xi}$ is positive definite and invertible. Redundant constraints must instead be reduced to an independent, compatible set.

We also need to know how each Fourier mode correlates with the constraints. Using \eqref{eq:noise-cov}, \eqref{eq:unconst-grf}, and \eqref{eq:unconst-samples}, together with the Fourier normalization of subsection \ref{subsec:samp-funcs}, we obtain the cross-covariance between each Fourier amplitude and the constraint vector,
\begin{equation}
    \langle V_{0} (\boldsymbol{\kappa}) \boldsymbol{\mathcal{I}} [V_{0}]^{\intercal} \rangle = \frac{1}{N_{\rm pix}} \sum_{\boldsymbol{\kappa}^{\prime}} \mathbf{H} (\boldsymbol{\kappa}^{\prime})^{\intercal} \langle V_{0} (\boldsymbol{\kappa}) \bar{V}_{0} (\boldsymbol{\kappa}^{\prime}) \rangle = P(\kappa) \mathbf{H} (\boldsymbol{\kappa})^{\intercal} \, .
\end{equation}
This cross-covariance determines how information about the constraint values changes the expected potential. Modes that correlate strongly with a constraint respond more strongly to its prescribed value; modes with zero prior power cannot contribute.

For a jointly Gaussian field and constraint vector, the conditional mean is linear in the specified constraint values. Thus, if those values are denoted by $\mathbf{d}$, the expected Fourier amplitude is
\begin{equation}
    \mu_{\mathbf{d}} (\boldsymbol{\kappa}) \equiv \langle V_{0} (\boldsymbol{\kappa}) | \boldsymbol{\mathcal{I}} [V_{0}] = \mathbf{d} \rangle = P(\kappa) \mathbf{H}^{\intercal} (\boldsymbol{\kappa}) \boldsymbol{\Xi}^{-1} \mathbf{d} \, .
\end{equation}
The inverse covariance combines the requested values while accounting for correlations between constraints. The cross-covariance then translates that combination into a mean field. Applying the constraint operators to this mean verifies that it has precisely the specified values:
\begin{equation}\label{eq:sampling-on-mean}
    \boldsymbol{\mathcal{I}} [\mu_{\mathbf{d}}] = \left[ \frac{1}{N_{\rm pix}} \sum_{\boldsymbol{\kappa}} P(\kappa) \bar{\mathbf{H}} (\boldsymbol{\kappa}) \mathbf{H} (\boldsymbol{\kappa})^{\intercal} \right] \boldsymbol{\Xi}^{-1} \mathbf{d} = \mathbf{d} \, .
\end{equation}
The conditional mean does not by itself provide a random realization. We must also retain the fluctuations that remain possible after fixing the constraints. These can be extracted from the unconstrained draw by subtracting the conditional mean associated with its own measured values:
\begin{equation}
    R(\boldsymbol{\kappa}) = V_{0} (\boldsymbol{\kappa}) - \mu_{\boldsymbol{\mathcal{I}} [V_{0}]} (\boldsymbol{\kappa}) \, .
\end{equation}
By construction, this residual has zero constraint values. Moreover, its cross-covariance with the original constraint vector vanishes:
\begin{equation}
    \langle R(\boldsymbol{\kappa}) \boldsymbol{\mathcal{I}} [V_{0}]^{\intercal} \rangle = P(\kappa) \mathbf{H} (\boldsymbol{\kappa})^{\intercal} - P(\kappa) \mathbf{H} (\boldsymbol{\kappa})^{\intercal} \boldsymbol{\Xi}^{-1} \boldsymbol{\Xi} = 0 \, .
\end{equation}
The residual and the constraint vector are jointly Gaussian, so this absence of correlation implies statistical independence. Consequently, the distribution of the residual depends on the prior covariance and the fixed constraint geometry, but not on the prescribed constraint values.

We can therefore retain this residual and replace only the conditional mean. This is the Hoffman--Ribak construction \cite{1991ApJ...380L...5H}:
\begin{equation}\label{eq:Hoffman-Ribak-const}
    V_{\rm c} (\boldsymbol{\kappa}) = R (\boldsymbol{\kappa}) + \mu_{\mathbf{c}} (\boldsymbol{\kappa}) = V_{0} (\boldsymbol{\kappa}) + \Delta V (\boldsymbol{\kappa}) \, ,
\end{equation}
where $\Delta V(\boldsymbol{\kappa}) \equiv \mu_{\mathbf{c}} (\boldsymbol{\kappa}) - \mu_{\boldsymbol{\mathcal{I}} [V_{0}]} (\boldsymbol{\kappa}) = P(\kappa) \mathbf{H} (\boldsymbol{\kappa})^{\intercal} \mathbf{\Xi}^{-1} \boldsymbol{\rho}$ is the correction. It has constraint values $\boldsymbol{\rho}$, and hence
\begin{equation}\label{eq:sampling-on-cnst-potential}
    \boldsymbol{\mathcal{I}} [V_{\rm c}] = \boldsymbol{\mathcal{I}} [V_{0}] + \boldsymbol{\rho} = \mathbf{c} \, .
\end{equation}
The construction therefore satisfies the targets and samples the correct conditional Gaussian distribution: it combines the mean associated with the desired values with a residual drawn from the appropriate, target-independent distribution. The conditional Gaussian distribution obtained through this construction is defined for a fixed constraint geometry. Varying the underlying Hamiltonian path changes the locations and orientations of the constraints and, consequently, the conditional mean and covariance of the potential. The linear-target ensemble considered in this work therefore combines realizations drawn from different conditional Gaussian distributions, with the geometrical variability determined by the path-generation procedure described in subsection \ref{subsec:traj-construction}.

For numerical evaluation, the constraint covariance contains entries with different physical dimensions and potentially very different magnitudes. Potential values, gradients, and Hessian components have characteristic prior scales $\sigma$, $\tau$, and $\nu$, respectively. We use these scales to express the constraints in dimensionless form. With the six-component ordering used above, the required rescaling matrix is
\begin{equation}\label{eq:diag-rescaling}
    \mathbf{D} = \bigoplus_{i=1}^{N_{\gamma}} \mathrm{diag}(\sigma, \tau, \tau, \nu, \nu, \nu) \, ,  
\end{equation}
where the direct sum places one block at each sampling location. Dividing each constraint by its corresponding scale gives
\begin{equation}\label{eq:rescaled-quantities}
    \tilde{\mathbf{H}} = \mathbf{D}^{-1} \mathbf{H} \, , \quad \tilde{\boldsymbol{\rho}} = \mathbf{D}^{-1} \boldsymbol{\rho} \, , \quad \tilde{\boldsymbol{\Xi}} = \mathbf{D}^{-1} \boldsymbol{\Xi} \mathbf{D}^{-1} \, .
\end{equation}
This removes disparities arising from the characteristic amplitudes of different derivative orders. It does not remove correlations between constraints or guarantee that every rescaled component has unit variance.

The construction satisfies the prescribed discrete constraints in exact arithmetic. Figure \ref{fig:rnd-potentials} illustrates the conditioning procedure by showing the unconstrained and constrained potentials, the correction, and the constraint curve.

In our numerical tests, lowering the spectral cutoff $\kappa_{\rm c}$ or increasing the number of constraint points $N_\gamma$ worsened the conditioning of the rescaled covariance matrix. A lower cutoff suppresses short-wavelength fluctuations, while denser sampling reduces the distance between neighboring constraint points. Both effects can strengthen correlations among the constraints. Using fewer constraint points reduced the residuals of the imposed constraints and left more freedom for the potential to vary between them. In the cases with more sparsely sampled constraints, local minima in the resulting potentials trapped the background fields during their evolution. Increasing the cutoff improved conditioning over the range tested, but sufficiently high cutoffs produced uphill segments along the prescribed curve, even when the imposed transverse curvature was held fixed.

\section{Dynamical setup}
\label{sec:dyn_setup}

For each constrained potential constructed in section \ref{sec:GRF_method}, we evolve two canonical scalar fields with a Euclidean field-space metric and their linear perturbations. The curve used to impose the constraints provides a geometrical prescription for shaping the potential, while the actual background trajectory follows from the field equations. Evolving the full background system therefore allows us to assess how closely the fields follow the prescribed valley and whether slow-roll evolution persists through its turns. We characterize these effects using the potential derivatives evaluated along the dynamical trajectory and the separate measures of longitudinal and transverse acceleration.

The same evolving background determines the coupled dynamics of the perturbations. We employ the amplitude--phase formulation developed in ref.~\cite{Pena:2026xgn} to follow their evolution and compute the curvature and isocurvature power spectra, together with their cross-correlation. We also construct the phase-space covariance matrix, which retains the correlations involving the canonical momenta and specifies the Gaussian quantum state for each potential realization. Below, we present the background equations and diagnostics, the perturbation equations and initial-state prescription, and the observables used to compare the resulting evolution across the ensemble.

\subsection{Inflation and background dynamics}
\label{subsec:inflation}

The dynamics follow from
\begin{equation}\label{eq:action}
    S = \int \mathrm{d}^{4}x \, \sqrt{-g} \left( \frac{M_{\rm Pl}^{2}}{2} R - \frac{1}{2}g^{\mu\nu} \delta_{AB} \, \partial_{\mu} \phi^{A} \, \partial_{\nu} \phi^{B} - V \right)  \, ,
\end{equation}
where $R$ is the Ricci scalar, $G$ is Newton's constant, and $A,B \in \{ 1,2 \}$ label the two scalar fields. We use the metric signature $(-,+,+,+)$ and $M_{\rm Pl} = (8 \pi G)^{-1/2}$. Let $V_{\rm c}(\boldsymbol{\phi})$ denote the constrained realization in the amplitude convention of section \ref{sec:GRF_method}. The physical potential entering the action is $V(\boldsymbol{\phi}) = \left(8 \times 10^{-10} \, M_{\rm Pl}^{4} \right) V_{\rm c} (\boldsymbol{\phi})$. We use the same factor for all $1024$ realizations and for every background and perturbation calculation in this section. All potential derivatives entering the evolution equations are derivatives of this rescaled potential. Field-space indices are raised and lowered with $\delta_{AB}$. We retain $M_{\rm Pl}$ explicitly in the equations, although numerical quantities are expressed in reduced Planck units.

On a spatially flat Friedmann--Lemaître--Robertson--Walker (FLRW) background, we decompose the fields as 
\begin{equation}\label{eq:nv_pert}
    \phi^{A}(\mathbf{x},t) \equiv \varphi^{A} (t) + \delta\phi^{A}(\mathbf{x},t) \, .
\end{equation}
The homogeneous evolution satisfies
\begin{gather}
    \ddot{\varphi}^{A} + 3H \dot{\varphi}^{A} + \partial^{A} V = 0 \, ,  \label{eq:back_field} \\
    H^{2} = \frac{1}{3 M_{\mathrm{Pl}}^{2}} \! \left( \frac{1}{2} |\dot{\boldsymbol{\varphi}}|^{2} + V \right) 
     \, , \label{eq:hubble} \\
    \dot{H} = - \frac{1}{2 M_{\mathrm{Pl}}^{2}} |\dot{\boldsymbol{\varphi}}|^{2} \, , \label{eq:h_dot}
\end{gather}
where $H \equiv \dot{a} / a$, $|\dot{\boldsymbol{\varphi}}|^{2} \equiv \delta_{AB} \dot{\varphi}^{A} \dot{\varphi}^{B}$, and dots denote cosmic-time derivatives. The potential and its derivatives are evaluated on the evolving background.

The constraint curve $\boldsymbol{\gamma}(s)$ introduced in section \ref{sec:GRF_method} specifies where the potential is conditioned; it is distinct from the solution $\varphi^{A}(t)$ of the background equations. In particular, the discrete targets on the potential, gradient and, Hessian do not impose a kinematic constraint on the motion. We initialize the fields at the starting point, $\boldsymbol{\varphi}(t_{0}) = \boldsymbol{\gamma}(0)$, with the terminal-velocity prescription
\begin{equation}\label{eq:terminal}
    \dot{\varphi}^{A} (t_{0}) = - \frac{1}{3H(t_{0})} \left. \partial^{A} V \right|_{\boldsymbol{\phi} = \boldsymbol{\varphi} (t_{0})} \, .
\end{equation}
Substituting this velocity into the Friedmann constraint gives
\begin{equation}\label{eq:terminal:H}
    H^2(t_{0}) = \left. \frac{ V + \sqrt{ V^2 + \frac{2}{3} M_{\mathrm{Pl}}^{2} |\nabla_{\phi} V|^{2} } }{6 M_{\mathrm{Pl}}^{2}} \right|_{\boldsymbol{\phi} = \boldsymbol{\varphi} (t_{0})} \, .
\end{equation}
The positive root enforces the Friedmann constraint on the expanding branch. This is an initial-condition prescription, motivated by friction-dominated motion, rather than an approximation imposed throughout the subsequent evolution. The full equations are integrated even during rapid turns.

We denote the elapsed number of e-folds by $N = \log[a(t) / a(t_{0})]$ and define the first Hubble slow-roll parameter as
\begin{equation}\label{eq:end}
    \epsilon \equiv - \frac{\dot{H}}{H^2} = \frac{|\dot{\boldsymbol{\varphi}}|^{2}}{2 M_{\rm Pl}^{2} H^{2}}.
\end{equation}
Accelerated expansion occurs for $\epsilon < 1$; the end-of-inflation surface used below is the crossing of $\epsilon = 1$ terminating the inflationary interval under consideration. For $|\dot{\boldsymbol{\varphi}}| \ne 0$, the instantaneous adiabatic unit vector is
\begin{equation}
    e_{\cal R}^{A} \equiv \frac{\dot{\varphi}^{A}}{|\dot{\boldsymbol{\varphi}}|} \, .
\end{equation}
We choose the orthogonal isocurvature unit vector $\mathbf{e}_{\cal S}$ to have components $(e_{\cal S}^{1}, e_{\cal S}^{2}) = (e_{\cal R}^{2}, -e_{\cal R}^{1})$, thereby fixing its orientation. Following the sign convention for longitudinal acceleration in ref.~\cite{Pena:2026xgn}, we define
\begin{equation}\label{eq:eta_par_eta_perp}
    \eta_{\parallel} \equiv \frac{e_{\cal R}^{A} \ddot{\varphi}_{A}}{H |\dot{\boldsymbol{\varphi}}|} , \quad \eta_{\perp} \equiv \frac{e_{\mathcal{S}}^{A} \ddot{\varphi}_{A}}{H |\dot{\boldsymbol{\varphi}}|} .
\end{equation}
Here $\eta_{\perp}$ is signed; its magnitude is the nonnegative turn-rate parameter used in ref.~\cite{Pena:2026xgn}. These definitions imply the exact identity 
\begin{equation}
    |\ddot{\varphi}|^{2} = H^{2} |\dot{\varphi}|^{2} \left( \eta_{\parallel}^{2} + \eta_{\perp}^{2} \right) \, .
\end{equation}
We call $\epsilon \ll 1$ and $|\eta_{\parallel}| \ll 1$ the slow-roll regime and $|\eta_{\perp}| \ll 1$ the slow-turn regime. Slow roll therefore does not require slow turn. In particular, a curved dynamical trajectory requires a transverse force: the vanishing normal-gradient targets at the discrete constraint locations do not imply vanishing transverse acceleration along the actual solution.

\efolds

\constraints

Figure \ref{fig:efolds} illustrates the effects of imposing the constraints on a representative realization. The upper-left panel shows the unconstrained Gaussian random potential, with the prescribed constraint path superimposed as a semitransparent dashed gray curve. The upper-right panel shows the corresponding constrained potential and the actual inflationary trajectory, represented by a black curve with arrows indicating the direction of motion. The lower panels show the e-fold maps of the unconstrained and constrained potentials, respectively. This comparison distinguishes the path used to construct the constraints from the trajectory obtained by evolving the background equations in the resulting potential.

To compare the realized dynamics with the construction targets, we evaluate the gradient and Hessian projections $e_{\cal X}^{A} \partial_{A} V\big|_{\boldsymbol{\phi} = \boldsymbol{\varphi} (t)}$ and $e_{\cal X}^{A} e_{\cal Y}^{B} \partial_{A} \partial_{B} V \big|_{\boldsymbol{\phi} = \boldsymbol{\varphi} (t)}$, where $\mathcal{X}, \mathcal{Y} \in \{ \mathcal{R}, \mathcal{S} \}$ and all derivatives are evaluated along the background trajectory $\boldsymbol{\varphi}(t)$. Figure \ref{fig:constraints} shows the differences between these projections and the corresponding target values introduced in section \ref{sec:GRF_method}. The five panels display the mode and the $68.27\%$ and $95.45\%$ highest-density intervals (HDIs) for an ensemble of $1024$ constrained realizations, one for each of the $1024$ paths in the catalogue described in section \ref{subsec:traj-construction}. These intervals enclose the most densely populated regions containing the specified fractions of the ensemble probability, chosen to correspond to the conventional $1\sigma$ and $2\sigma$ coverage levels of a Gaussian distribution, respectively. The semitransparent black curve shows the individual realization whose potential and trajectory are displayed in figure \ref{fig:efolds}.

These differences characterize how the local potential structure encountered by the evolving fields departs from the prescribed targets. They should not be interpreted solely as residual errors in imposing the constraints: the targets are specified at discrete locations in the spline frame $(\mathbf{T}_{i},\mathbf{N}_{i})$, whereas the plotted projections are evaluated along the dynamical trajectory in its instantaneous frame $(\mathbf{e}_{\cal R},\mathbf{e}_{\cal S})$. Both the evaluation points and the projection directions may therefore differ. In particular, the prescribed $m_{\perp}^{2}$ is a local Hessian target, not by itself the effective isocurvature fluctuation mass along the evolving background. Figure \ref{fig:srst-params} complements these potential-based diagnostics by showing the slow-roll and slow-turn parameters.

All $1024$ realizations in the linear-target ensemble sustain at least $60$ e-folds of inflation. This result demonstrates that the prescribed local structure reliably supports prolonged accelerated expansion across the entire numerical ensemble, despite the stochastic freedom retained in the surrounding potential.

\srstparams

\subsection{Optimized dynamics of field fluctuations}
\label{sec:perturbations}

The constrained potentials generated in section \ref{sec:GRF_method} determine both the background evolution and the coupled dynamics of the field fluctuations. To follow these fluctuations across the ensemble, we employ the amplitude--phase formulation developed in ref.~\cite{Pena:2026xgn}, specialized to two canonical scalar fields with a Euclidean field-space metric. This formulation is particularly suitable for the trajectories considered here, as it retains the coupled dynamics of the field fluctuations through successive turns of the background while avoiding the explicit integration of rapidly oscillating overall phases. We summarize the equations and initial conditions required for this application, together with the construction of the observables. The derivation of the underlying canonical and symplectic structure can be found in that reference.

We work in the spatially flat gauge, in which the linear field fluctuations coincide with the gauge-invariant field perturbations on flat hypersurfaces. After eliminating the lapse and shift constraints, their quadratic action becomes
\begin{equation}\label{eq:action-perturbations}
    S_{(2)} = \frac{1}{2} \int \mathrm{d}^{4}x \, a^{3} \left( \delta_{AB} \delta\dot{\phi}^{A} \delta\dot{\phi}^{B} - \frac{1}{a^{2}} \delta_{AB} \nabla \delta\phi^{A} \cdot \nabla \delta\phi^{B} - \mathcal{M}^{2}_{AB} \delta\phi^{A} \delta\phi^{B} \right) \, ,
\end{equation}
where $\nabla$ denotes the gradient with respect to the comoving spatial coordinates. The effective mass-squared matrix is
\begin{equation}\label{eq:m_orig}
    \mathcal{M}^{2}_{AB} \equiv \partial_{B} \partial_{A} V - \frac{1}{a^{3}M_{\mathrm{Pl}}^{2}} \frac{\mathrm{d}}{\mathrm{d} t} \! \left( \frac{a^{3}}{H} \dot{\varphi}_{A} \dot{\varphi}_{B} \right) \, .
\end{equation}
All background quantities in eq.~\eqref{eq:m_orig}  are evaluated along the dynamical trajectory $\varphi^{A}(t)$. The first term is the potential Hessian, while the second accounts for the gravitational constraints. Consequently, the perturbation dynamics depend on both the local structure of the potential and the background velocity and acceleration. We retain both contributions without imposing slow-roll or slow-turn approximations.

To evolve the fluctuations, we introduce their Fourier amplitudes through
\begin{equation}
    \delta\phi^{A} (\mathbf{x},t) = \frac{1}{(2\pi)^{3/2}} \int \mathrm{d}^{3} \mathbf{k} \, \Phi^{A} (\mathbf{k},t) e^{i \mathbf{k} \cdot \mathbf{x}} \, .
\end{equation}
Here $\mathbf{k}$ is the cosmological comoving wavevector, distinct from the field-space wave covector $\boldsymbol{\kappa}$ used to construct the random potential. We then introduce conformal time, defined by $\mathrm{d}\tau \equiv \mathrm{d}t / a$, and the rescaled variables $v^{A} \equiv a \Phi^{A}$. After an integration by parts in the action, these variables have canonical momenta $\pi_{A} \equiv \delta_{AB} v^{\prime B}$, where primes denote conformal-time derivatives. Their equations of motion take the matrix form
\begin{equation}\label{eq:coor_trans_eq_mov}
    \mathbf{v}^{\prime\prime} + \mathbf{\Omega}^{2}\mathbf{v} = \mathbf{0} \, ,
\end{equation}
where the effective frequency-squared matrix is
\begin{equation}\label{eq:eff_freq}
    \Omega^{2}_{AB}(k,\tau) \equiv \left( k^{2} - \frac{a^{\prime\prime}}{a} \right) \! \delta_{AB} + a^{2} \mathcal{M}^{2}_{AB} \, .
\end{equation}
Here $k \equiv |\mathbf{k}|$ is the cosmological comoving wavenumber. The rescaling by $a$ removes the conformal-time friction term, leaving a system of coupled oscillators with a real symmetric frequency-squared matrix.

We express eq.~\eqref{eq:coor_trans_eq_mov} in a fixed Cartesian field-space frame. For the Euclidean metric, the fixed Cartesian frame is already parallel transported along the background trajectory, so no additional time-dependent frame transport is required. The instantaneous adiabatic and isocurvature vectors introduced in section \ref{subsec:inflation} generally rotate relative to this frame; they are used below to project the evolved fluctuations onto the physically relevant directions. 

Let $\mathbf{U} = \begin{pmatrix} \mathbf{u}_{1} & \mathbf{u}_{2} \end{pmatrix}$ denote the $2 \times 2$ complex-valued matrix formed from two independent complex mode solutions of the equation of motion \eqref{eq:coor_trans_eq_mov}. We expand the canonical field operators as
\begin{equation}\label{eq:mode-expan}
    \hat{v}^{A}(\mathbf{k}, \tau) = \sum_{\hat{\alpha} = 1}^{2} \Big[ \bar{U}^{A}_{\hat{\alpha}} (k, \tau) \hat{a}_{\hat{\alpha}}(\mathbf{k}) + U^{A}_{\hat{\alpha}} (k, \tau) \hat{a}^{\dagger}_{\hat{\alpha}} (- \mathbf{k}) \Big] \, ,
\end{equation}
where $\hat{\alpha}$ labels the independent mode solutions and a bar denotes complex conjugation. The creation and annihilation operators satisfy
\begin{equation}
    \big[ \hat{a}_{\hat{\alpha}}(\mathbf{k}) , \hat{a}^{\dagger}_{\hat{\beta}}(\mathbf{k}^{\prime}) \big] = \delta_{\hat{\alpha}\hat{\beta}} \delta^{3} (\mathbf{k} - \mathbf{k}^{\prime}) \, ,
\end{equation}
with the remaining commutators vanishing. The initial vacuum is defined by $\hat{a}_{\hat{\alpha}} (\mathbf{k}) | 0 \rangle = 0$. With the conjugation convention in eq.~\eqref{eq:mode-expan}, canonical normalization requires
\begin{equation}\label{eq:canon-conds}
    \begin{pmatrix} \bar{\mathbf{U}} \mathbf{U}^{\intercal} - \mathbf{U} \bar{\mathbf{U}}^{\intercal} & \bar{\mathbf{U}} \mathbf{U}^{\prime\intercal} - \mathbf{U} \bar{\mathbf{U}}^{\prime\intercal} \\ \bar{\mathbf{U}}^{\prime} \mathbf{U}^{\intercal} - \mathbf{U}^{\prime} \bar{\mathbf{U}}^{\intercal} & \bar{\mathbf{U}}^{\prime} \mathbf{U}^{\prime\intercal} - \mathbf{U}^{\prime} \bar{\mathbf{U}}^{\prime\intercal} \end{pmatrix} = \begin{pmatrix} \mathbf{0} & i \mathbf{I} \\ -i \mathbf{I} & \mathbf{0} \end{pmatrix} \, ,
\end{equation}
where $\mathbf{I}$ is the two-dimensional identity matrix. These relations fix the normalization and mutual symplectic orthogonality of the mode solutions. Because $\mathbf{\Omega}^{2}$ is real and symmetric, eq.~\eqref{eq:coor_trans_eq_mov} preserves both relations once they are imposed initially.

Direct integration of the complex modes requires resolving their rapid subhorizon oscillations. The amplitude--phase formulation separates an overall oscillatory phase from each mode by writing
\begin{equation}\label{eq:amp-phase-decomp}
    \mathbf{u}_{\hat{\alpha}} = \mathbf{r}_{\hat{\alpha}} e^{i \theta_{\hat{\alpha}}} \, ,
\end{equation}
where $\mathbf{r}_{\hat{\alpha}}$ is a complex two-component amplitude vector and $\theta_{\hat{\alpha}}$ is a real phase. The amplitude must remain complex because the coupled field components can acquire different relative phases. The separation in eq.~\eqref{eq:amp-phase-decomp} nevertheless contains a redundant overall phase, which we fix by imposing
\begin{equation}\label{eq:phase-gauge}
    \mathrm{Im} \, (\bar{\mathbf{r}}_{\hat{\alpha}} \cdot \mathbf{r}_{\hat{\alpha}}^{\prime}) = 0 \, .
\end{equation}
With this choice, the normalization in eq.~\eqref{eq:canon-conds} determines the phase velocity:
\begin{equation}\label{eq:phase-vel}
    \theta_{\hat{\alpha}}^{\prime} = \frac{1}{2r_{\hat{\alpha}}^{2}} \, ,
\end{equation}
where $r_{\hat{\alpha}}^{2} = \bar{\mathbf{r}}_{\hat{\alpha}} \cdot \mathbf{r}_{\hat{\alpha}}$ is the squared norm of the amplitude vector. Equation \eqref{eq:phase-vel} therefore allows the phase derivatives to be eliminated from the evolution equations.

Substituting eq.~\eqref{eq:amp-phase-decomp} into \eqref{eq:coor_trans_eq_mov}, and using eqs.~\eqref{eq:phase-gauge} and \eqref{eq:phase-vel}, gives the closed amplitude system
\begin{equation}\label{EOM-AP-decomp}
    \mathbf{r}_{\hat{\alpha}}^{\prime\prime} + \left( \mathbf{\Omega}^{2} - \frac{1}{4r_{\hat{\alpha}}^4} \mathbf{I} \right) \mathbf{r}_{\hat{\alpha}} + i \left[ \frac{1}{r_{\hat{\alpha}}^2} \mathbf{r}_{\hat{\alpha}}^{\prime} - \frac{(r_{\hat{\alpha}}^{2})^{\prime}}{2r_{\hat{\alpha}}^{4}} \mathbf{r}_{\hat{\alpha}} \right] = \mathbf{0} \, .
\end{equation}
No summation over $\hat{\alpha}$ is implied in eqs.~\eqref{eq:amp-phase-decomp}--\eqref{EOM-AP-decomp}. Each amplitude vector evolves under the same background-dependent frequency-squared matrix. This reformulation retains the full linear perturbation dynamics while avoiding explicit integration of the overall phases. Relative phases between the field components remain encoded in the complex amplitudes.

To complete the evolution problem, we initialize each mode in the instantaneous oscillator vacuum. At the initialization time $\tau_{\rm in}$ of a given mode, we diagonalize $\mathbf{\Omega}^{2}$ and denote its real orthonormal eigenvectors by $\mathbf{w}_{\hat{\alpha}}$. Provided that the corresponding eigenvalues $\omega_{\hat{\alpha}}^{2}$ are positive, the initial amplitudes are
\begin{equation}\label{eq:init-cond}
    \mathbf{r}_{\hat{\alpha}} (\tau_{\rm in}) = \frac{\mathbf{w}_{\hat{\alpha}}}{\sqrt{2\omega_{\hat{\alpha}}}} \bigg|_{\tau_{\rm in}} \, , \quad \mathbf{r}_{\hat{\alpha}}^{\prime} (\tau_{\rm in}) = \mathbf{0} \, ,
\end{equation}
where $\omega_{\hat{\alpha}} |_{\tau_{\rm in}}$ is the square root of the $\hat{\alpha}$-th eigenvalue of $\mathbf{\Omega}^{2} |_{\tau_{\rm in}}$. Together with eq.~\eqref{eq:phase-gauge}, these initial amplitudes imply $\theta_{\hat{\alpha}}^{\prime}(\tau_{\rm in}) = \omega_{\hat{\alpha}}$. No initial values for the phases themselves are required: the amplitude equations depend only on their derivatives, which are determined by the amplitudes, and the overall phases cancel from the observables considered here. The initial conditions in eq.~\eqref{eq:init-cond} therefore specify the instantaneous oscillator vacuum without requiring the phases to be reconstructed or evolved.

In the present calculations, we choose the physical injection scale according to
\begin{equation}\label{eq:inj-scale}
    \frac{k}{a(N_{\rm in})} = 10^{5} H_{\rm end} \, ,
\end{equation}
where $N_{\rm in}$ is the injection e-fold and $H_{\rm end}$ is the Hubble rate at the end of inflation for the corresponding realization. The background is therefore evolved first to determine its endpoint and the quantities entering this prescription. Although the ratio in eq.~\eqref{eq:inj-scale} is fixed, $H_{\rm end}$, and hence the selected comoving wavenumbers, can differ across realizations.

The evolved field fluctuations are projected along and orthogonal to the background trajectory to obtain the curvature and isocurvature perturbations, respectively:
\begin{equation}\label{eq:adiab-entrop-pert}
    \hat{\mathcal{X}}(\mathbf{k},\tau) = \frac{H}{|\dot{\boldsymbol{\varphi}}|} e_{\cal X}^{A} \hat{\Phi}_{A} = \frac{H}{a |\dot{\boldsymbol{\varphi}}|} e_{\cal X}^{A} \hat{v}_{A} \, ,
\end{equation}
where $\mathcal{X} \in \{ \mathcal{R}, \mathcal{S} \}$ identifies the corresponding projection. Both the normalization and the projection vectors in eq.~\eqref{eq:adiab-entrop-pert} are evaluated on the evolving background. Their time dependence accounts for the changing speed and direction of the trajectory.

For a fixed potential realization, the dimensionless power spectra are defined by
\begin{equation}\label{eq:two-point-func}
    \langle \hat{\mathcal{X}}(\mathbf{k},\tau) \hat{\mathcal{Y}}(\mathbf{k}^{\prime},\tau) \rangle = \frac{2\pi^{2}}{k^{3}} \mathcal{P}_{\cal XY} (k,\tau) \, \delta^{3}(\mathbf{k} + \mathbf{k}^{\prime}) \, .
\end{equation}
Here the expectation value is taken in the quantum state evolving from the initial vacuum. It is distinct from the statistical average over constrained potential realizations. The diagonal components describe the curvature and isocurvature power, while the off-diagonal component describes their cross-correlation.

The spectra can be computed directly from the amplitude vectors, without reconstructing the phases. Indeed, the combination of mode functions entering the equal-time field correlator satisfies
\begin{equation}\label{eq:real-correlator}
    \bar{\mathbf{U}} \mathbf{U}^{\intercal} = \sum_{\hat{\alpha}=1}^{2} \mathbf{R}_{\hat{\alpha}} \mathbf{R}_{\hat{\alpha}}^{\intercal} \, ,
\end{equation}
where $\mathbf{R}_{\hat{\alpha}} = \begin{pmatrix} \mathrm{Re} \, \mathbf{r}_{\hat{\alpha}} & \mathrm{Im} \, \mathbf{r}_{\hat{\alpha}} \end{pmatrix}$ is a real matrix. The overall phase cancels separately in each mode contribution, while canonical normalization ensures that the sum is real and symmetric. Substituting eqs.~\eqref{eq:mode-expan} and \eqref{eq:adiab-entrop-pert} into eq.~\eqref{eq:two-point-func}, and using eq.~\eqref{eq:real-correlator}, gives
\begin{equation}\label{eq:def_PRR}
    \mathcal{P}_{\mathcal{X}\mathcal{Y}} = \frac{k^{3}}{2\pi^{2}} \left( \frac{H}{a |\dot{\varphi}|} \right)^{2} \sum_{\hat{\alpha}=1}^{2}  \mathbf{e}_{\cal X}^{\intercal} \mathbf{R}_{\hat{\alpha}} \mathbf{R}_{\hat{\alpha}}^{\intercal} \mathbf{e}_{\cal Y} \, .
\end{equation}
Thus, the curvature, isocurvature, and cross-power spectra follow from quadratic combinations of the evolved amplitudes projected onto the instantaneous adiabatic and isocurvature directions. The cross-spectrum $\mathcal{P}_{\cal RS}$ is signed and changes sign if the isocurvature basis vector is reversed. The autospectra and the magnitude $|\mathcal{P}_{\cal RS}|$ are independent of this orientation convention. 

\spectramode

Figure \ref{fig:ps-mode} shows the time evolution of these spectra for a mode initialized at $N_{\rm in} = 2.5$, with its comoving wavenumber held fixed throughout each realization. The evolution is plotted against $N-N_{*}$, where $N_{*}$ is determined separately for each realization by the horizon-crossing condition $k = a(N_{*}) H(N_{*})$. This alignment compares the mode evolution relative to horizon crossing, rather than at a common elapsed time or a common comoving wavenumber across the ensemble.

\spectrafull

Figure \ref{fig:ps-full} instead shows the spectra evaluated at the end of inflation, defined by $\epsilon = 1$, as functions of
\begin{equation}\label{eq:x-coord}
    x \equiv \log \left( \frac{k}{aH} \right) \bigg|_{\epsilon = 1}\,.
\end{equation}
Different wavenumbers are sampled by injecting modes at successive times separated by $\Delta N_{\rm in} = 0.25$, beginning at $N_{\rm in}=0.25$, and evolving each mode to the end of inflation. All injections use eq.~\eqref{eq:inj-scale}. The horizontal coordinate therefore expresses each comoving wavenumber relative to the comoving Hubble scale at the end of inflation of the corresponding realization. Positive values correspond to modes that remain subhorizon at that time and should not be interpreted as frozen primordial perturbations. Numerically, the end-of-inflation surface is located using the discrete stopping condition on the background evolution, so the spectra are evaluated near $\epsilon = 1$ with an accuracy determined by the numerical time step.

\subsection{Tensor perturbations and spectral parameters}
\label{subsec:tensor-spectral-params}

The scalar spectra describe both the scale dependence of the curvature perturbation and its coupling to the isocurvature sector. Tensor perturbations provide a complementary diagnostic. For the minimally coupled scalar fields considered here, the transverse-traceless metric perturbations are not sourced by scalar fluctuations at linear order, and their evolution depends on the realized potential through the background expansion. Comparing the scalar and tensor spectra therefore helps distinguish the effects of this expansion from the additional evolution associated with the coupled scalar perturbations.

For either tensor polarization, the canonically normalized mode function $u_{\rm T}(k,\tau)$ obeys
\begin{equation}
    u_{\rm T}^{\prime\prime} + \omega_{\rm T}^{2} u_{\rm T} = 0 \, , \quad \text{where} \quad \omega_{\rm T}^{2} \equiv k^{2} - \frac{a^{\prime\prime}}{a} \, .
\end{equation}
The two polarizations obey identical equations and are initialized in the same vacuum state, so it is sufficient to evolve a single mode function. We include both polarizations in the tensor spectrum. For the derivation of the tensor perturbation equations and their canonical quantization, we refer to ref.\,\cite{Baumann:2011}.

As in the multifield scalar sector, symplectic evolution preserves the canonical normalization of the tensor modes. For each polarization, this normalization is expressed by the conserved Wronskian
\begin{equation}
    \bar{u}_{\rm T} u_{\rm T}^{\prime} - u_{\rm T} \bar{u}_{\rm T}^{\prime} = i \, .
\end{equation}
Following the amplitude--phase formulation introduced in subsection \ref{sec:perturbations}, we write
\begin{equation}
    u_{\rm T} = \rho_{\rm T} e^{i \theta_{\rm T}} \, .
\end{equation}
The Wronskian condition then gives
\begin{equation}
    2 \rho_{\rm T}^{2} \theta_{\rm T}^{\prime} = 1 \, ,
\end{equation}
so the phase velocity is determined entirely by the amplitude. This relation closes the amplitude equation without requiring the phase to be evolved separately, while preserving the canonical normalization:
\begin{equation}
    \rho_{\rm T}^{\prime\prime} + \omega_{\rm T}^{2} \rho_{\rm T} - \frac{1}{4\rho_{\rm T}^{3}} = 0 \, .
\end{equation}
Thus, as in the scalar calculation, the phase need not be reconstructed to evaluate the power spectrum. At the injection time, the instantaneous oscillator vacuum is specified by
\begin{equation}
    \rho_{\rm T} (\tau_{\rm in}) = \frac{1}{\sqrt{2\omega_{\rm T}(\tau_{\rm in})}} \, , \quad \rho_{\rm T}^{\prime} (\tau_{\rm in}) = 0 \, ,
\end{equation}
provided that $\omega_{\mathrm T}^{2} (\tau_{\mathrm{in}}) > 0$. We use the physical injection scale \eqref{eq:inj-scale} and evolve each tensor mode on the corresponding background to the numerical end-of-inflation surface. 

With the normalization inherited from the quadratic tensor action, the dimensionless tensor spectrum, including both polarizations, is
\begin{equation}
    \mathcal{P}_{\rm T} (k,\tau) = \frac{4k^{3}}{\pi^{2}a^{2}M_{\rm Pl}^{2}} \rho_{\rm T}^{2} \, .
\end{equation}
We calculate the tensor-to-scalar ratio from the spectra evaluated at the end of inflation,
\begin{equation}
    r(k) \equiv \left. \frac{\mathcal{P}_{\rm T}}{\mathcal{P}_{\cal RR}} \right|_{\epsilon=1} \, ,
\end{equation}
without invoking a slow-roll approximation in their evolution. The resulting ratio therefore incorporates the effects of departures from slow roll and of any transfer from isocurvature to curvature perturbations after horizon crossing. The joint characterization of the curvature spectrum and the tensor-to-scalar ratio provides a means of assessing how the stochastic structure of the potential influences the amplitude and scale dependence of the primordial perturbations.

For each of the $1024$ realizations in the linear-target ensemble, we define the pivot mode as the mode that crosses the Hubble radius $55$ e-folds before the end of inflation, at $N_{*} = N_{\rm end} - 55$. We denote the scale factor and Hubble parameter at that time by $a_{*} \equiv a(N_{*})$ and $H_{*} \equiv H(N_{*})$, respectively. The horizon-crossing condition gives $k_{*} = a_{*}H_{*}$. Since $a_{*}/a_{\rm end} = e^{-55}$, the pivot coordinate is
\begin{equation}
    x_{*} \equiv \log \! \left( \frac{k_{*}}{a_{\rm end}H_{\rm end}}\right) = -55 + \log \! \left( \frac{H_*}{H_{\rm end}} \right).
\end{equation}
To compare the spectra across realizations and fit their scale dependence around their respective pivot scales, we use
\begin{equation}\label{eq:u-coord}
    u \equiv \log \! \left(\frac{k}{k_{*}}\right) = x - x_{*} \, .
\end{equation}
Figure \ref{fig:pivot-panels} shows the curvature spectra and tensor-to-scalar ratios across the ensemble over the interval $|\log(k/k_{*})| \leq 5.8$. To characterize their distributions at the pivot, we linearly interpolate the logarithms of the curvature power spectrum and the tensor-to-scalar ratio as functions of $u$, retaining only realizations whose spectral ranges contain the pivot. The resulting pivot values are used to construct Gaussian kernel density estimates of the probability densities per unit logarithmic interval.

To characterize the scale dependence of the curvature spectrum, we introduce
\begin{equation}
    f(u) \equiv \left. \log\mathcal{P}_{\cal RR} \right|_{\epsilon=1} \, .
\end{equation}
Since differentiation with respect to $u$ is equivalent to differentiation with respect to $\log k$, the local scalar spectral index and its running are given by
\begin{equation}\label{eq:spectral-params}
    n_{s}(u) = 1 + \frac{\mathrm{d}f}{\mathrm{d}u} \, , \quad \alpha_{s}(u) = \frac{\mathrm{d}n_{s}}{\mathrm{d}u} = \frac{\mathrm{d}^{2}f}{\mathrm{d}u^{2}} \, .
\end{equation}

\pivotpanels

Individual realizations of the constrained potential exhibit spectral structure over different ranges of wavenumbers. Consequently, the local spectral parameters \eqref{eq:spectral-params} may vary appreciably across nearby scales and need not coincide with those inferred from a smooth parametrization of the primordial spectrum over a finite interval. To characterize the spectra in terms of such a parametrization, we approximate the logarithm of the curvature spectrum by a quadratic polynomial around the pivot scale,
\begin{equation}\label{eq:spectral-indices}
    \log\mathcal{P}_{\cal RR} |_{\epsilon=1} \simeq \log A_{s}^{\rm fit} + (n_{s}^{\rm fit}-1)\log\!\left(\frac{k}{k_{*}}\right) + \frac{1}{2} \alpha_{s}^{\rm fit} \log^{2}\!\left(\frac{k}{k_{*}}\right) \, ,
\end{equation}
where $A_{s}^{\rm fit}$, $n_{s}^{\rm fit}$, and $\alpha_{s}^{\rm fit}$ denote the fitted scalar amplitude, scalar spectral index, and running of the spectral index, respectively. These parameters characterize the scale dependence of the spectrum over the fitting interval, rather than its local derivatives evaluated directly at the pivot.

For each realization, we fit the scalar and tensor spectra independently by quadratic least squares in logarithmic power as a function of $u=\log(k/k_*)$. For the tensor spectrum, the constant term of the fit is $\log A_{\rm T}^{\rm fit}$. The fitted tensor-to-scalar ratio at the pivot is therefore
\begin{equation}\label{tns-to-scl-ratio-pivot}
    r^{\rm fit} \equiv \frac{A_{\rm T}^{\rm fit}}{A_{s}^{\rm fit}} \, .
\end{equation}
We assign equal weight to the original spectral samples within the interval $| \log(k/k_{*}) | \le W$, where $W$ denotes the logarithmic half-width of the fitting window. By varying $W$, we assess the extent to which the inferred spectral parameters depend on the range of scales over which the spectra are characterized.

We construct the ensemble statistics from the values of $A_{\rm s}^{\rm fit}$, $n_{\rm s}^{\rm fit}$, $\alpha_{\rm s}^{\rm fit}$, and $r^{\rm fit}$ obtained for each realization. For a given fitting window, we retain only those realizations with a finite pivot coordinate whose spectra cover the entire interval and contain at least three sampling points, with finite and strictly positive scalar and tensor power spectra at all selected points. Consequently, the number of contributing realizations depends on the adopted value of $W$.

We characterize the resulting distributions through their medians and modes. The medians are computed directly from the ensemble samples, while the modes are determined from Gaussian kernel density estimates, with bandwidths prescribed by Scott’s rule. Following the logarithmic probability-density convention adopted for the power spectra in figure \ref{fig:ps-full}, we estimate the probability densities per unit logarithmic interval for $A_{s}^{\rm fit}$ and $r^{\rm fit}$, and per unit linear interval for $n_{s}^{\rm fit}$ and $\alpha_{s}^{\rm fit}$. In particular, the fitted tensor-to-scalar ratio is calculated for each realization before constructing its probability distribution, rather than from the ensemble statistics of the fitted amplitudes. Table \ref{tab:pivot-fit-statistics} summarizes the resulting spectral parameters for different fitting-window half-widths $W$. The scalar amplitudes reported here correspond to the common potential normalization specified in section \ref{subsec:inflation}, so their dispersion reflects differences among realizations at fixed normalization.

Figure \ref{fig:pivot-panels} illustrates the dispersion of the curvature spectrum and the tensor-to-scalar ratio across the ensemble in the vicinity of the pivot scale. Although individual realizations exhibit nontrivial spectral structure, the curvature amplitudes and tensor-to-scalar ratios remain concentrated around characteristic values. This behavior is particularly evident in the probability densities displayed in the right panels, which characterize the statistical variability of these quantities at the pivot across the constrained potential realizations.

\begin{table}[t]
    \centering
    \small
    \setlength{\tabcolsep}{4.5pt}
    \renewcommand{\arraystretch}{1.2}
    \begin{tabular}{ccrrrrrrrr}
        \hline
        & & \multicolumn{2}{c}{$10^{9} A_{s}^{\rm fit}$}
          & \multicolumn{2}{c}{$n_{s}^{\rm fit}$}
          & \multicolumn{2}{c}{$\alpha_{s}^{\rm fit}$}
          & \multicolumn{2}{c}{$r^{\rm fit}$} \\
        \cline{3-4}\cline{5-6}\cline{7-8}\cline{9-10}
        $W$ & $N_{\rm r}$
        & median & mode
        & median & mode
        & median & mode
        & median & mode \\
        \hline
        0.50 & 993 & 2.156 & 1.948 & 1.0015 & 0.8394 & $-1.0361$ & $-1.8513$ & 0.0626 & 0.0688 \\
        1.00 & 974 & 2.045 & 1.802 & 0.9973 & 0.9511 & $-0.1601$ & $-0.4456$ & 0.0658 & 0.0746 \\
        1.50 & 966 & 2.038 & 1.824 & 0.9903 & 0.9911 & $ 0.0535$ & $ 0.1657$ & 0.0656 & 0.0732 \\
        2.00 & 949 & 2.117 & 1.934 & 0.9688 & 0.9735 & $ 0.0109$ & $ 0.0243$ & 0.0632 & 0.0696 \\
        2.50 & 937 & 2.154 & 2.012 & 0.9763 & 0.9818 & $-0.0194$ & $-0.0414$ & 0.0619 & 0.0667 \\
        3.00 & 917 & 2.175 & 2.062 & 0.9704 & 0.9657 & $-0.0017$ & $ 0.0007$ & 0.0612 & 0.0651 \\
        4.00 & 880 & 2.173 & 2.067 & 0.9775 & 0.9754 & $-0.0015$ & $-0.0105$ & 0.0614 & 0.0647 \\
        5.00 & 845 & 2.156 & 2.085 & 0.9760 & 0.9765 & $-0.0017$ & $-0.0059$ & 0.0616 & 0.0640 \\
        \hline
    \end{tabular}
    \caption{Medians and modes of the fitted primordial spectral parameters for different logarithmic fitting-window half-widths $W$. The number $N_{\rm r}$ denotes the realizations contributing to each fitting window. The modes of $A_{s}^{\rm fit}$ and $r^{\rm fit}$ are defined with respect to probability densities per unit logarithmic interval, whereas those of $n_{s}^{\rm fit}$ and $\alpha_{s}^{\rm fit}$ are defined with respect to linear probability densities. The comparison illustrates the sensitivity of the inferred spectral parameters to the range of scales over which the spectra are characterized.}
    \label{tab:pivot-fit-statistics}
\end{table}

The results in table \ref{tab:pivot-fit-statistics} provide a complementary characterization of the spectra over finite ranges of wavenumbers. While the inferred scalar amplitude and tensor-to-scalar ratio exhibit relatively weak variations with the fitting-window size, the spectral index and, in particular, its running are considerably more sensitive to the adopted range of scales. For sufficiently broad fitting windows, the magnitude of the median running decreases from values of order unity to values of order $10^{-3}$, while the median scalar spectral index approaches $0.97$.

This behavior illustrates the distinction between the spectral structure present over narrow ranges of wavenumbers and the scale dependence inferred from a smooth parametrization of the primordial spectrum over broader intervals. It should be noted, however, that the number of contributing realizations decreases as the fitting window increases. The variation of the ensemble statistics with $W$ therefore reflects both the dependence of the fitted parameters on the range of scales and the changing composition of the contributing ensemble.

Finally, the pivot-centered coordinate introduced in eq.\,\eqref{eq:u-coord} provides a common reference for comparing the scale dependence of the primordial spectra across realizations. The identification of this reference with a present-day observational wavenumber depends on the subsequent expansion history, including the reheating stage, as discussed in \cite{Liddle:2003}. Moreover, the spectral parameters inferred through the finite-window fits considered here characterize the primordial spectra within the adopted statistical ensemble and should be distinguished from those inferred through observational likelihood analyses. Our objective is instead to assess the extent to which this relatively simple construction yields primordial spectral parameters close to those inferred from cosmological observations.

\subsection{Phase-space correlations}
\label{sec:wigner-ellipse}

The power spectra introduced in section \ref{sec:perturbations} describe the field--field correlations of the perturbations. A complete characterization of their Gaussian quantum state also requires the field--momentum and momentum--momentum correlations, which are contained in the phase-space covariance matrix. The quadratic Hamiltonian preserves Gaussianity and the initially vanishing first moments, so this matrix completely specifies the evolving state. We follow the conventions of ref.~\cite{Pena:2026xgn}, where the general construction and its symplectic properties are derived, and present the expressions needed for the numerical evaluation and interpretation of figure \ref{fig:ellipsoid}. Throughout this subsection, expectation values refer to the quantum state for a fixed realization of the potential, rather than to an average over the ensemble of potentials.

\ellipsoid

To introduce phase-space coordinates, we decompose the Fourier operators into their real and imaginary parts,
\begin{equation}
    \begin{aligned}
        \hat{x}^{A}_{\rm R} \equiv \frac{\hat{x}^{A} + \hat{x}^{\dagger A}}{\sqrt{2}} \, , \qquad \hat{x}^{A}_{\rm I} \equiv \frac{\hat{x}^{A} - \hat{x}^{\dagger A}}{\sqrt{2}i} \, ,
    \end{aligned}
\end{equation}
where $x \in \{ v, \pi \}$. The reality condition $\hat{x}^{A} (-\mathbf{k},\tau) = \hat{x}^{\dagger A} (\mathbf{k},\tau)$ implies that the real quadratures are even under $\mathbf{k} \mapsto -\mathbf{k}$, whereas the imaginary quadratures are odd. Their values at opposite wavevectors are therefore redundant. We remove this redundancy by taking $\mathbf{k}$ in a domain $\mathcal{K}$ containing one representative of each nonzero pair $\{ \mathbf{k}, -\mathbf{k} \}$, while retaining both the real and imaginary parts of the field and momentum operators at every representative.

For the original Fourier operators, translation invariance gives correlators proportional to $\delta^{3} (\mathbf{k} + \mathbf{k}^{\prime})$. Forming real and imaginary quadratures introduces both $\delta^{3} (\mathbf{k} - \mathbf{k}^{\prime})$ and $\delta^{3} (\mathbf{k} + \mathbf{k}^{\prime})$. The latter has no support when both arguments belong to $\mathcal{K}$. Consequently, the quadrature anticommutators take the form
\begin{equation}
    \Big\langle \Big\{ \hat{x}_{\rm S}^{A} (\mathbf{k},\tau) , \hat{y}_{\rm S^{\prime}}^{B} (\mathbf{k}^{\prime}, \tau) \Big\} \Big\rangle = \Sigma_{xy}^{AB} (k,\tau) \delta_{\rm SS^{\prime}} \delta^{3}(\mathbf{k} - \mathbf{k}^{\prime}) \, .
\end{equation}
Here $\mathrm{S}, \mathrm{S}^{\prime} \in \{ \mathrm{R} , \mathrm{I} \}$. For the vacuum initialization and subsequent evolution considered here, the two sectors have identical covariances and remain uncorrelated. We exclude the zero mode from this construction.

For either sector, we  order the canonical variables as $\mathbf{X}_{\rm S} = \begin{pmatrix} v_{\rm S}^{1} & v_{\rm S}^{2} & \pi_{\rm S}^{1} & \pi_{\rm S}^{2} \end{pmatrix}^{\intercal}$. Their spectral covariance is the $4 \times 4$ real symmetric matrix
\begin{equation}
    \mathbf{\Sigma} = \begin{pmatrix} \mathbf{\Sigma}_{vv} & \mathbf{\Sigma}_{v \pi} \\ \mathbf{\Sigma}_{\pi v} & \mathbf{\Sigma}_{\pi \pi} \end{pmatrix} \, ,
\end{equation}
with $2 \times 2$ blocks $\mathbf{\Sigma}_{xy}$ and $\mathbf{\Sigma}_{\pi v} = \mathbf{\Sigma}_{v \pi}^{\intercal}$. The covariance matrix can be computed directly from the amplitude variables evolved in section \ref{sec:perturbations}. Using $\mathbf{R}_{\hat{\alpha}} \equiv \begin{pmatrix} \mathrm{Re} \, \mathbf{r}_{\hat{\alpha}} & \mathrm{Im} \, \mathbf{r}_{\hat{\alpha}} \end{pmatrix}$, we introduce
\begin{equation}
    \mathbf{P}_{\hat{\alpha}} \equiv \mathbf{R}_{\hat{\alpha}}^{\prime} + \theta_{\hat{\alpha}}^{\prime} \mathbf{R}_{\hat{\alpha}} \mathbf{J} \, , \quad \text{with} \quad \mathbf{J} \equiv \begin{pmatrix} 0 & 1 \\ -1 & 0 \end{pmatrix} \, .
\end{equation}
The matrix $\mathbf{P}_{\hat{\alpha}}$ contains the real and imaginary parts of $\mathbf{r}_{\hat{\alpha}}^{\prime} + i \theta_{\hat{\alpha}}^{\prime} \mathbf{r}_{\hat{\alpha}}$, the momentum amplitude obtained after removing the overall phase from $\mathbf{u}_{\hat{\alpha}}^{\prime}$. Substituting the amplitude--phase decomposition \eqref{eq:amp-phase-decomp} into the equal-time anticommutators, the overall phases cancel separately for each mode. The covariance blocks therefore take the explicit form
\begin{subequations}
    \begin{align}
        \mathbf{\Sigma}_{vv} &= \sum_{\hat{\alpha}=1}^{2} \big( \bar{\mathbf{r}}_{\hat{\alpha}} \mathbf{r}_{\hat{\alpha}}^{\intercal} + \mathbf{r}_{\hat{\alpha}} \bar{\mathbf{r}}_{\hat{\alpha}}^{\intercal} \big) \, , \\
        \mathbf{\Sigma}_{v \pi} &= \sum_{\hat{\alpha}=1}^{2} \big[ \bar{\mathbf{r}}_{\hat{\alpha}} (\mathbf{r}_{\hat{\alpha}}^{\prime} + i \theta_{\hat{\alpha}}^{\prime} \mathbf{r}_{\hat{\alpha}})^{\intercal} + \mathbf{r}_{\hat{\alpha}} (\bar{\mathbf{r}}_{\hat{\alpha}}^{\prime} - i \theta_{\hat{\alpha}}^{\prime} \bar{\mathbf{r}}_{\hat{\alpha}})^{\intercal} \big] \, ,
        \\
        \mathbf{\Sigma}_{\pi v} &= \sum_{\hat{\alpha}=1}^{2} \big[ (\bar{\mathbf{r}}_{\hat{\alpha}}^{\prime} - i \theta_{\hat{\alpha}}^{\prime} \bar{\mathbf{r}}_{\hat{\alpha}}) \mathbf{r}_{\hat{\alpha}}^{\intercal} + (\mathbf{r}_{\hat{\alpha}}^{\prime} + i \theta_{\hat{\alpha}}^{\prime} \mathbf{r}_{\hat{\alpha}}) \bar{\mathbf{r}}_{\hat{\alpha}}^{\intercal} \big] \, , \\
        \mathbf{\Sigma}_{\pi\pi} &= \sum_{\hat{\alpha}=1}^{2} \big[ (\bar{\mathbf{r}}_{\hat{\alpha}}^{\prime} - i \theta_{\hat{\alpha}}^{\prime} \bar{\mathbf{r}}_{\hat{\alpha}}) (\mathbf{r}_{\hat{\alpha}}^{\prime} + i \theta_{\hat{\alpha}}^{\prime} \mathbf{r}_{\hat{\alpha}})^{\intercal} + (\mathbf{r}_{\hat{\alpha}}^{\prime} + i \theta_{\hat{\alpha}}^{\prime} \mathbf{r}_{\hat{\alpha}}) (\bar{\mathbf{r}}_{\hat{\alpha}}^{\prime} - i \theta_{\hat{\alpha}}^{\prime} \bar{\mathbf{r}}_{\hat{\alpha}})^{\intercal} \big] \, .
    \end{align}
\end{subequations}
Using the real matrices $\mathbf{R}_{\hat{\alpha}}$ and $\mathbf{P}_{\hat{\alpha}}$ defined above, these expressions can be assembled compactly as
\begin{equation}
    \mathbf{\Sigma} = 2 \sum_{\hat{\alpha}=1}^{2} \begin{pmatrix} \mathbf{R}_{\hat{\alpha}} \mathbf{R}_{\hat{\alpha}}^{\intercal} & \mathbf{R}_{\hat{\alpha}} \mathbf{P}_{\hat{\alpha}}^{\intercal} \\ \mathbf{P}_{\hat{\alpha}} \mathbf{R}_{\hat{\alpha}}^{\intercal} & \mathbf{P}_{\hat{\alpha}} \mathbf{P}_{\hat{\alpha}}^{\intercal} \end{pmatrix} \, .
\end{equation}
This expression supplies all second moments without reconstructing the oscillatory phases. Its upper-left block is proportional to the field correlator used to calculate the power spectra \eqref{eq:def_PRR}, with the factor of two arising from our anticommutator convention, while the other blocks retain the correlations involving the canonical momenta.

The initial conditions \eqref{eq:init-cond} specify a pure Gaussian oscillator vacuum. With our normalization, its covariance matrix satisfies $\det\mathbf{\Sigma} = 1$. Linear Hamiltonian evolution preserves this determinant through its symplectic structure, as discussed in reference \cite{Pena:2026xgn}. The full phase-space volume consequently remains constant, although individual variances and correlations evolve.

To compare the field and momentum fluctuations on a common scale, figure \ref{fig:ellipsoid} uses the rescaled canonical coordinates
\begin{equation}
    \tilde{\mathbf{X}}_{\rm S} \equiv \mathbf{D}_{k} \mathbf{X}_{\rm S} \, , \quad \tilde{\mathbf{\Sigma}} \equiv \mathbf{D}_{k} \mathbf{\Sigma} \mathbf{D}_{k}^{\intercal} \, ,
\end{equation}
where $\mathbf{D}_{k} \equiv \mathrm{diag}(k^{1/2}, k^{1/2}, k^{-1/2}, k^{-1/2})$. The comoving wavenumber $k$ remains fixed during the evolution. This rescaling preserves the canonical commutators and the determinant of the covariance matrix. All components are expressed in fixed orthonormal field-space axes; they are not projections onto the evolving adiabatic and isocurvature directions.

For either sector, the Wigner function in the rescaled canonical coordinates is
\begin{equation}
    W(\tilde{\mathbf{X}}_{\rm S}) = \frac{1}{\pi^{2} \sqrt{\det\tilde{\mathbf{\Sigma}}}} \exp \big( - \tilde{\mathbf{X}}_{\rm S}^{\intercal} \tilde{\mathbf{\Sigma}}^{-1} \tilde{\mathbf{X}}_{\rm S} \big) \, .
\end{equation}
Its constant-value surfaces are ellipsoids. The off-diagonal panels of figure \ref{fig:ellipsoid} show the projections of the ellipsoid $\tilde{\mathbf{X}}_{\rm S}^{\intercal} \tilde{\mathbf{\Sigma}}^{-1} \tilde{\mathbf{X}}_{\rm S} = 1$ onto the six coordinate planes. Each plane is selected by two distinct entries of $\tilde{\mathbf{X}}_{\rm S}$, denoted by $\tilde{x}_{\rm S}^{A}$ and $\tilde{y}_{\rm S}^{B}$. The corresponding projected boundary satisfies
\begin{equation}
    \begin{pmatrix} \tilde{x}_{\rm S}^{A} & \tilde{y}_{\rm S}^{B} \end{pmatrix} \begin{pmatrix} \tilde{\Sigma}_{xx}^{AA} & \tilde{\Sigma}_{xy}^{AB} \\ \tilde{\Sigma}_{yx}^{BA} & \tilde{\Sigma}_{yy}^{BB} \end{pmatrix}^{-1} \begin{pmatrix} \tilde{x}_{\rm S}^{A} \\ \tilde{y}_{\rm S}^{B} \end{pmatrix} = 1 \, ,
\end{equation}
with no summation over $A$ or $B$. Each $\tilde{\Sigma}_{xy}^{AB}$ denotes a scalar entry of the rescaled covariance block $\tilde{\mathbf{\Sigma}}_{xy}$. The eigenvectors of the displayed $2 \times 2$ covariance matrix determine the ellipse orientation, and the square roots of its eigenvalues give the semiaxis lengths. These ellipses are projections of the full ellipsoid, rather than sections obtained by fixing the other coordinates to zero.

The diagonal panels display the one-dimensional marginal distribution of each entry $\tilde{x}_{\rm S}^{A}$,
\begin{equation}
    p_{\tilde{x}_{\rm S}^{A}} (z) = \frac{1}{\sqrt{\pi \tilde{\Sigma}_{xx}^{AA}}} \exp \left( - \frac{z^{2}}{\tilde{\Sigma}_{xx}^{AA}} \right) \, ,
\end{equation}
with $\mathrm{Var}(\tilde{x}_{\rm S}^{A}) = \tilde{\Sigma}_{xx}^{AA} / 2$, again without summation over $A$. Thus the diagonal curves and projected ellipses use the same covariance matrix convention; the ellipse semiaxes are $\sqrt{2}$ times the standard deviations along their principal directions.

Figure \ref{fig:ellipsoid} illustrates the evolution of a single mode in one constrained potential realization, initialized at $N_{\rm in} = 0.5$ using the vacuum prescription and physical injection scale in section \ref{sec:perturbations}. Colors identify successive stages of the evolution and the corresponding positions along the background trajectory. The changing widths of the marginal distributions and the deformation and rotation of the projected Wigner ellipses show how the evolving frequency matrix redistributes fluctuations and correlations among the canonical variables. Although the projected areas can vary, the four-dimensional volume enclosed by the corresponding Wigner ellipsoid remains constant under symplectic evolution. The figure thus illustrates the development of correlations and squeezing under symplectic evolution. These deformations do not by themselves imply decoherence: the complete Gaussian state remains pure under the linear Hamiltonian dynamics considered here.

\section{Polynomial plateau potentials for short inflationary trajectories}
\label{sec:polynomial-potentials}

The linear target profile studied in sections \ref{sec:GRF_method} and \ref{sec:dyn_setup} supports extended inflation along winding valleys in a bounded region of field space. We now ask whether extended inflation can also occur when the total length $L$ of the dynamical trajectory is smaller than $M_{\rm Pl}$. To explore this possibility, we retain the Gaussian conditioning framework of section \ref{sec:GRF_method} and prescribe a longitudinal potential that is nearly flat over much of the construction curve. Our choice is motivated by the quadratic plateau potential discussed by Kallosh and Linde in ref.\,\cite{Kallosh_2022}, which approaches its plateau through inverse-power corrections. We construct a separate set of realizations for this background study using the exact Fourier point evaluations described in appendix \ref{app:Fourier_imp}.

\lindeprofile

We retain the hexagonal lattice and cubic B-spline prescription of subsection \ref{subsec:traj-construction} and choose the following field-space scales for the plateau realizations. We adopt a periodic field-space domain $[-0.3 \, M_{\rm Pl}, 0.3 \, M_{\rm Pl}]^2$, with a nearest-neighbor separation $\ell_{\rm s} = M_{\rm Pl} / 15$. The reference Gaussian ensemble follows the spectral prescription \eqref{eq:potential-ps}, with $\gamma = 0$ and $\kappa_{\rm c} = 140 \, M_{\rm Pl}^{-1}$.

In addition to modifying the longitudinal target profile, we allow the amplitude of the surrounding random landscape to differ from the reference normalization adopted in subsection \ref{subsec:uncnst-grf}. Denoting the normalized reference spectrum by $P(\boldsymbol{\kappa})$, we generate the unconstrained Fourier amplitudes according to
\begin{equation}
    V_{0} (\boldsymbol{\kappa}) = b \sqrt{P(\kappa)} \, \eta(\boldsymbol{\kappa}) \, ,
\end{equation}
with $b=0.6$ for the realizations considered here. The scales $\sigma$, $\tau$, and $\nu$ used to prescribe the constraints retain their definitions with respect to the normalized reference spectrum. Since the overall covariance amplitude cancels from the Gaussian conditioning correction, this modification preserves the conditional mean associated with the prescribed targets while reducing the amplitude of the residual stochastic fluctuations. After conditioning, we multiply the entire plateau potential by the same factor $8 \times 10^{-10} \, M_{\rm Pl}^{4}$ used in section \ref{subsec:inflation} for all dynamical results in this section.

Let $L_\gamma$ denote the length of the prescribed spline and let $\ell$ be the arc length measured along it from its starting point. We use the normalized coordinate $s=\ell/L_{\gamma}$ of eqs.\,\eqref{eq:curve-length}--\eqref{eq:tangent-normal} and reserve $L$ for the length traveled by the dynamical background trajectory. Writing $\chi=L_{\gamma}(1-s)$ for the remaining arc length along the spline, we replace the linear target \eqref{eq:target-potential} by
\begin{equation}\label{eq:Linde-potential}
    V_{\rm target}(s) = V_{\rm i} \, \frac{L_{\gamma}^{2}+\mu^{2}}{L_{\gamma}^{2}} \frac{\chi^{2}}{\chi^{2}+\mu^{2}} \, .
\end{equation}
Here $V_{\rm i}>0$ fixes the initial height, for which we adopt $V_{\rm i}=\sigma$, while $\mu>0$ is a field-space scale controlling the transition from the plateau to the quadratic region near the endpoint. The normalization ensures that $V_{\rm target}(0)=V_{\rm i}$ for every $\mu$. For $\chi\gg\mu$, the profile is nearly constant; decreasing $\mu$ therefore reduces its longitudinal slope over most of the curve without increasing $L_{\gamma}$.

The local prescription follows section \ref{subsec:target-constraints}, with longitudinal derivatives obtained from the target potential \eqref{eq:Linde-potential}. We retain a vanishing normal gradient and a positive transverse curvature, choosing $m_{\perp}^{2}=\nu$, with $\nu$ defined in section \ref{subsec:uncnst-grf}. The mixed Hessian component satisfies the curvature compatibility relation \eqref{eq:normal-gradient-cond}. For all plateau realizations considered in figure \ref{fig:potential-linde}, these conditions are imposed at discrete points using the exact Fourier point-evaluation method of appendix \ref{app:Fourier_imp}. The same evaluation prescription is used to sample the unconstrained field, compute the constraint covariance, and construct the conditioning correction. The imposed constraints thus shape the intended inflationary valley, while the actual trajectory remains determined by the multifield equations of motion.

Figure \ref{fig:potential-linde} shows the effect of varying $\mu$ at fixed prescribed curve geometry and initial target height. Smaller values of $\mu$ flatten the longitudinal profile over a larger fraction of the curve and increase the inflationary duration over the range shown. For the illustrated realization with $\mu=0.04 \, M_{\rm Pl}$, the background accumulates $N_{\rm end} \simeq 55.84$ e-folds while traveling a total distance $L \simeq 0.858 \, M_{\rm Pl}$. Both field components satisfy $\lvert\phi^A\rvert < 0.13 \, M_{\rm Pl}$ throughout this trajectory. The example therefore realizes more than $50$ e-folds along a sub-Planckian trajectory while both field components remain confined to a sub-Planckian range.

\section{Discussion}
\label{sec:disc}

We have presented a method for constructing random inflationary potentials whose local structure is prescribed at discrete points along a meandering curve. The construction combines a Gaussian random field with linear constraints on the potential, its gradient, and its Hessian, using their joint covariance to generate the corresponding conditional realizations. This allows a descending and transversely confining structure to be embedded within a landscape that retains stochastic freedom. The statistical question addressed by this construction differs from that of unconstrained random landscapes: we investigate the dynamics and perturbations of potentials designed to support extended inflation, rather than estimate how frequently such potentials occur in the original Gaussian ensemble.

The distinction between the constraint curve and the dynamical trajectory is essential to interpreting the results. The Hamiltonian path and its spline representation determine where the local target data are imposed, but they do not constrain the fields to follow that curve. The background instead evolves under the full equations of motion, responding to the potential and its derivatives at the positions actually reached. Consequently, the differences displayed in figure \ref{fig:constraints} contain information about both the displacement from the constraint curve and the rotation of the instantaneous adiabatic and isocurvature directions relative to the frame used in the construction. They cannot be identified solely with numerical errors in satisfying the constraints. The finite set of local targets provides a means of shaping the landscape, while the duration and detailed evolution of inflation remain dynamical outputs.

All 1024 realizations in the linear-target ensemble sustain at least 60 e-folds of accelerated expansion. This result highlights how the combination of meandering valley geometries and local constraints on the potential can consistently support prolonged inflation within a bounded region of field space. Figure \ref{fig:srst-params} shows that the first Hubble slow-roll parameter remains small over much of the evolution, while the longitudinal and transverse acceleration parameters exhibit broader distributions. These results illustrate why slow roll and slow turn must be assessed separately. A small kinetic contribution to the background energy density does not require the direction of motion to vary slowly, and individual realizations can experience episodes of appreciable turning without immediately terminating inflation. Since the transverse acceleration parameter is signed, its ensemble mode alone does not characterize the typical turn magnitude; the highest-density regions and individual trajectories provide additional information about departures from slow turn.

The perturbation spectra provide a complementary measure of the sensitivity to the surrounding landscape. For the modes displayed in figure \ref{fig:ps-mode}, the curvature power approaches a nearly constant value after horizon crossing, while the isocurvature power decreases substantially and remains suppressed relative to the curvature power. The dispersion across realizations nevertheless persists, particularly in the isocurvature and cross-correlation spectra. Figure \ref{fig:ps-full} similarly shows the most densely populated spectral values across the ensemble, together with realization-dependent structure. The pivot-centered spectra in figure \ref{fig:pivot-panels} further illustrate how the curvature amplitudes and tensor-to-scalar ratios are distributed across realizations while retaining nontrivial scale dependence. Thus, the local constraints can lead to broadly similar curvature evolution without eliminating the dependence of the coupled perturbations on the realized potential. The suppression of isocurvature power at late times does not, by itself, establish that its earlier coupling to the curvature perturbation was negligible.

These statistical comparisons require attention to how the realizations are aligned. The time-dependent spectra are compared relative to each realization’s horizon-crossing time, whereas the end-of-inflation spectra are expressed relative to either their Hubble scales at the end of inflation or their respective pivot wavenumbers. Moreover, the contributing fraction varies across the plotted ranges. The modal curves and highest-density regions in figures \ref{fig:ps-mode} and \ref{fig:ps-full} therefore characterize the distributions of the contributing realizations at each coordinate, rather than a fixed population throughout every panel. Modes that remain subhorizon at the end of inflation must also be distinguished from those whose curvature perturbations have approached a conserved value.

The statistical characterization of the spectral parameters around the pivot provides an additional perspective on the sensitivity of primordial observables to the underlying random landscape. As illustrated in table \ref{tab:pivot-fit-statistics}, the inferred scalar amplitude and tensor-to-scalar ratio are comparatively insensitive to the fitting-window size, whereas the spectral index and its running exhibit a stronger dependence on the range of scales over which the spectra are characterized. This distinction is particularly relevant in multifield models in which the coupling between curvature and isocurvature perturbations can generate realization-dependent spectral features. It suggests that the characterization of such models through a finite set of spectral parameters may conceal part of the information retained in the full primordial spectra. Establishing the observational implications of these features requires accounting for the subsequent expansion history and the sensitivity of cosmological measurements to their scale dependence.

The phase-space description retains information that is absent from the field power spectra alone. The covariance matrix includes the field--momentum and momentum--momentum correlations and specifies the complete Gaussian state within the linear treatment used here. The evolving Wigner ellipsoids in figure \ref{fig:ellipsoid} illustrate how the coupled dynamics redistribute fluctuations among the canonical variables. Their projections can change orientation and area even though the full phase-space volume is preserved by symplectic evolution. These deformations characterize squeezing and the development of correlations; they do not imply decoherence of the full state, which remains pure under the assumed quadratic Hamiltonian evolution.

The plateau construction in section \ref{sec:polynomial-potentials} illustrates a second way to sustain extended inflation in a bounded region of field space. A winding valley can accommodate a long path within that region, while a sufficiently shallow longitudinal profile can also support more than $50$ e-folds when the path itself is of sub-Planckian length. Varying $\mu$ illustrates the dependence on the profile shape within the plateau family.

The conclusions are presently restricted to two canonical fields, the adopted power spectrum and constraint prescription, and the finite family of paths considered. In the linear-target ensemble, we vary both the Hamiltonian path and the random potential in which its spline representation is embedded. The dispersion of the resulting observables therefore combines geometrical variation with the stochastic freedom remaining after conditioning. Repeated realizations at fixed path geometry would separate these contributions, while variations of the transverse curvature, correlation scale, and target slope would test how strongly the results depend on the construction parameters. The tests in section \ref{subsec:gaussian-cond} illustrate the trade-off between the conditioning of the covariance matrix and the fidelity with which the prescribed valley structure is reproduced. A broader scan over grid resolution, spectral cutoff, and constraint-point density would establish how sensitive the inferred ensemble distributions are to these choices.

The framework provides a controlled way to study how much information about a random landscape survives in inflationary observables once part of its local structure has been prescribed. The results demonstrate that extended inflation and comparatively smooth curvature spectra can coexist with realization-dependent turning and perturbation correlations in the ensemble studied here. Determining the extent to which this behavior persists for other constraint prescriptions, larger path families, and higher-dimensional field spaces is a natural next step.

\appendix

\section{Constrained realizations with exact Fourier point evaluations}
\label{app:Fourier_imp}

The construction in section \ref{sec:GRF_method} imposes constraints through local sampling functionals whose relation to pointwise quantities is limited by the polynomial approximation described in subsection \ref{subsec:sampling-operator}. An alternative is to evaluate the constraints directly from the Fourier representation of the potential. Since each numerical realization contains a finite set of Fourier modes, it defines a smooth periodic function throughout the field-space domain, including between grid points. Evaluating this function at the constraint locations removes the local sampling approximation while preserving the Gaussian conditioning framework of subsection \ref{subsec:gaussian-cond}. In our implementation, this approach also substantially reduces the computational time required to generate each constrained realization, making it particularly useful for exploring large ensembles of random potentials.

We retain the general Gaussian ensemble and trajectory construction framework introduced in subsections \ref{subsec:uncnst-grf} and \ref{subsec:traj-construction}. The modification introduced here concerns the sampling operator \eqref{eq:samp-operator}, which is replaced by evaluation of the finite Fourier expansion. The numerical parameters of the Gaussian ensemble and the target potential can be chosen independently of this sampling prescription. Throughout this appendix, we reuse the notation of section \ref{sec:GRF_method} for the resulting point-evaluation operators, kernels, and conditioning quantities. In particular, the sampling functional becomes
\begin{equation}
    \mathcal{S}_{i} [f] \equiv \frac{1}{N_{\rm pix}} \sum_{\boldsymbol{\kappa}} f(\boldsymbol{\kappa}) e^{i\boldsymbol{\kappa}\cdot\boldsymbol{\gamma}_i} = f(\boldsymbol{\gamma}_i) \, .
\end{equation}
The sum uses the same mode lattice and normalization as in eq.\,\eqref{eq:Fourier-conv}. Thus, “exact” refers to the spectrally accurate evaluation of the retained Fourier representation over a finite, physically relevant frequency range, rather than to the reconstruction of an underlying field containing arbitrarily short-wavelength modes. Spectral truncation remains part of the numerical ensemble, but no additional interpolation is needed at the constraint locations.

Comparison with eq.\,\eqref{eq:samp-operator} identifies the kernel replacement
\begin{equation}\label{eq:pointwise-kerlnel}
    w_{i} (\boldsymbol{\kappa}) \longrightarrow e^{-i\boldsymbol{\kappa}\cdot\boldsymbol{\gamma}_{i}} \, .
\end{equation}
The arrow denotes a replacement of the sampling prescription, not a limiting operation. With this phase kernel, eq.\,\eqref{eq:rescaled-kernels} defines $\mathbf H_{i}$ using the same derivative factors and frame projections. Equations \eqref{eq:lin-funcs}--\eqref{eq:unconst-samples} then apply without further changes. Because the Fourier sum is finite, differentiation can be performed term by term, and the resulting functionals evaluate derivatives of the same periodic function exactly at each location. The local frames are held fixed when applying these functionals, as in subsection \ref{subsec:samp-funcs}.

Equation \eqref{eq:pointwise-kerlnel} follows the phase convention of section \ref{sec:GRF_method}. If the discrete transform instead takes a grid location $\boldsymbol{\phi}_{\star}$ as its phase origin, the exponential contains $\boldsymbol{\gamma}_i-\boldsymbol{\phi}_{\star}$. The Fourier coefficients and evaluation kernels must use the same origin; this convention has no effect on the resulting potential.

The conditioning step requires no new probabilistic construction. We evaluate the unconstrained realization using $\boldsymbol{\mathcal{I}}$, form the discrepancy in eq.\,\eqref{eq:constraint-residue}, and compute the covariance in eq.\,\eqref{eq:joint-covvariance} with $\mathbf{H}$. In particular, the same exact point-evaluation functionals must be used to sample the unconstrained realization, compute the constraint covariance matrix, and construct the conditioning correction. Combining point-evaluation kernels with measurements obtained from a different sampler would not enforce the intended constraints.

For numerical evaluation, we retain the rescaling of eqs.\,\eqref{eq:diag-rescaling}--\eqref{eq:rescaled-quantities}. The Fourier-space correction is
\begin{equation}
    \Delta V (\boldsymbol{\kappa}) = P(\boldsymbol{\kappa}) \tilde{\mathbf{H}} (\boldsymbol{\kappa})^{\intercal} \tilde{\boldsymbol{\Xi}}^{-1} \tilde{\boldsymbol{\rho}} \, .
\end{equation}
This is the correction \eqref{eq:Hoffman-Ribak-const}, expressed in rescaled variables. Numerically, the action of $\tilde{\boldsymbol{\Xi}}^{-1}$ on $\tilde{\boldsymbol{\rho}}$ is obtained by solving the corresponding linear system, without explicitly forming the inverse. The argument in eqs.\,\eqref{eq:sampling-on-mean}--\eqref{eq:sampling-on-cnst-potential} therefore establishes both fulfillment of the pointwise constraints and sampling from the corresponding conditional Gaussian distribution. The residual fluctuations retain the freedom allowed by these constraints; their covariance is determined by the prior spectrum and the point-evaluation functionals, independently of the prescribed target values.

Exact point evaluation does not remove numerical sensitivity associated with nearly dependent constraints. Locations that are close compared with the scales carrying appreciable spectral power can produce strongly correlated functionals and a poorly conditioned covariance matrix. In our numerical implementation, we check positive definiteness, monitor the condition number of the rescaled covariance matrix, and verify the residual of the linear system. Exact satisfaction is an algebraic property of the construction; its numerical accuracy depends on the conditioning of this system. We use the local sampling operators of subsection \ref{subsec:sampling-operator} for the $1024$ linear-target realizations analyzed in section \ref{sec:dyn_setup} and the exact point-evaluation operators derived here for the plateau realizations in section \ref{sec:polynomial-potentials}.

Finally, this alternative changes how the constraints are evaluated, rather than how their target values are prescribed. Compatibility with a smooth valley remains a separate geometrical requirement, governed by the rotating-frame relations discussed in eqs.\,\eqref{eq:signed-curvature}--\eqref{eq:normal-gradient-cond}. Constraints at finitely many locations also leave freedom between those locations, so exact pointwise enforcement does not require the dynamical trajectory to coincide with the construction curve.

\begin{acknowledgments}

The authors would like to thank J.~R.~Bond, Guillem Domenech, Miranda Gálvez, Andrei Linde, Lorena Luján and Johor Peñalba for many fruitful discussions, as well as their technical support and feedback in the first versions of this paper. Some of the computations were performed on the cloud computational resources provided by Oracle. The work of GQ was funded in part by NSERC Discovery Grant ``Testing fundamental physics with B-modes on Cosmic Microwave Background anisotropy''. The work of JG was partially funded by Fondo Semilla 2026, granted by Dirección de Investigación at Universidad de Ingeniería y Tecnología. This project was funded by CONCYTEC through the PROCIENCIA program in the context of the research opportunity ``E041-2024-03. Proyectos de Investigación Básica'', contract number PE501087705-2024-PROCIENCIA.

\end{acknowledgments}

\bibliographystyle{JHEP}
\bibliography{random}
\end{document}